\documentclass[floatfix,aps,prb,twocolumn,superscriptaddress,10pt]{revtex4-2}
\usepackage[utf8]{inputenc}
\usepackage{amsmath}
\usepackage{amssymb}
\usepackage{graphicx}
\usepackage{dcolumn}
\usepackage{bm}
\usepackage{chemformula}
\usepackage{setspace}
\usepackage[normalem]{ulem}
\usepackage[caption=false]{subfig}

\DeclareUnicodeCharacter{2212}{-}

\def\C60{A$_x$C$_{60}$}

\def\HgCu3{HgCa$_2$Cu$_3$O$_{8+y}$}
\def\HgCu4{HgBa$_2$Ca$_3$Cu$_4$O$_{10+y}$}
\def\TlCu{Tl$_2$Ba$_2$CuO$_{6+\delta}$}
\def\TlCu3{Tl$_2$Ba$_2$Ca$_2$Cu$_3$O$_{10+y}$}
\def\TlCu4{Tl$_2$Ba$_2$Ca$_3$Cu$_4$O$_{12+y}$}

\def\BiCu3{Bi$_2$Sr$_2$Ca$_{2}$Cu$_3$O$_y$}

\def\8LSCO{La$_{1.88}$Sr$_{.12}$CuO$_4$}
\def\110LNSCO{La$_{1.5}$Nd$_{0.4}$Sr$_{0.1}$CuO$_{4}$}
\def\stage4LCO{La$_{2}$CuO$_{4+\delta}$}
\def\Y248{YBa$_2$Cu$_4$O$_8$}

\def\NbSe2{NbSe$_2$}
\def\TaSe2{TaSe$_2$}
\def\TiSe2{TiSe$_2$}
\def\NaCoOH2O{Na$_{0.3}$CoO$_{2y}$H$_2$O}
\def\MgB2{MgB${}_2$}

\def \agl {|\alpha_{GL}|}
\def \bgl {\beta_{GL}}
\def \tildep {\tilde{\psi}}
\def \tilnem {\tilde{\eta}}
\def \geohat {\hat{\lambda}_1}
\def \bichat {\hat{\lambda}_2}

\def \tpsi {\tau_{r_\psi}}
\def \tA {\tau_{r_A}}

\begin{document}

\title{Anisotropic vortex pinning and depinning dynamics in nematic superconductors with columnar defects}

\author{F. Castillo Menegotto}
\author{V. I. Bekeris}
\author{G. Pasquini}
\author{G. S. Lozano}
\affiliation{Universidad de Buenos Aires, Facultad de Ciencias Exactas y Naturales, Departamento de Física. Ciudad Universitaria, 1428, Buenos Aires, Argentina.}
\affiliation{CONICET - Universidad de Buenos Aires, Instituto de Física de Buenos Aires (IFIBA). Buenos Aires, Argentina}

\begin{abstract}
    In this work, we investigate the interaction between an elliptical vortex and a columnar defect within the time-dependent Ginzburg--Landau (TDGL) framework suited for nematic superconductors. We analyze the pinning and depinning dynamics of an isolated vortex trapped by the defect. From the vortex motion, we quantify the interaction force and use it to determine the depinning critical current density $J_c$ and the Labusch coefficient $\alpha_L$, emphasizing their anisotropy arising from nematic symmetry breaking. We then examine the pinning process for the vortex being captured by the defect and show that the nematic-superconducting coupling leads to power-law vortex trajectories that depend on the anisotropies of both the vortex viscosity and the Labusch coefficient.
\end{abstract}

\maketitle

\section{Introduction}

Over the last decade, local magnetic probes have made it possible to follow single vortices and to study how they interact with defects, bringing new attention to vortex pinning. For instance, experiments have measured the pinning force acting on individual vortices in different materials \cite{Embon2015, zhang_2015, zhang_2019}, as well as their motion at very high velocities under strong applied currents \cite{Embon2017}. In nematic superconductors, very recent experiments on heavy-ion-irradiated FeSe single crystals show that the combination of columnar defects (CDs) and nematic domain boundaries dramatically modifies vortex pinning and critical currents \cite{Ren2026}.

Artificial CDs with characteristic sizes comparable to the superconducting coherence length $\xi$ are known to be efficient pinning sites in type-II superconductors \cite{Civale1991, Silhanek1999, Civale2003, Torsello2020}. The resulting enhancement of the critical current density $J_c$, together with related pinning phenomena such as pinning by nematic domain walls, is relevant for applications \cite{Gurevich2007, Li2026irradiation} and also raises basic questions about how anisotropic vortices interact with these defects. In the low-field strong-pinning regime, vortex--vortex interactions become negligible compared to the pinning force \cite{zhang_2015}. In this regime, each vortex is pinned by a CD, and the vortex ensemble forms a ``Bose glass'' state \cite{Blatter1994, Nelson1, Nelson2}. This limit allows us to employ a single-vortex approximation, wherein the dynamics of each vortex can be studied independently \cite{Blatter1994}. 

From the theoretical side, Ginzburg--Landau studies of vortex motion in the presence of defects have been conducted in a variety of contexts and with different degrees of complexity for several decades \cite{Winiecki2002, Bespalov_2013, Sadovskyy2016}, and remain an active topic \cite{Benites_2026, Gutierrez2026}. Regarding the interaction with CDs, for instance, earlier work studied the vortex--columnar-defect interaction in 2D systems under the infinite-$\kappa$ approximation \cite{Maurer1998}.

On the other hand, a widely used theoretical approach to study the dynamics of multiple interacting vortices involves
molecular dynamics simulations \cite{daroca2010}. In this framework the equation of motion for the $i$-th vortex per unit length (in the absence of thermal fluctuations) is given by
\begin{equation} \label{eq:dinmol}
   0
   = -\boldsymbol{\nu} \frac{d\boldsymbol{r}_{v_i}}{dt}
     + \boldsymbol{f}_p(\boldsymbol{r}_{v_i})
     + \boldsymbol{J}(\boldsymbol{r}_{v_i}) \times \frac{\boldsymbol{\Phi}_0}{c},
\end{equation}
where $\boldsymbol{\nu}$ is in the general case a viscosity tensor \cite{Menegotto2025}, $\boldsymbol{f}_p$ is the force arising from interactions with defects and neighboring vortex segments, $\boldsymbol{J}$ is the net macroscopic current density, and $\boldsymbol{r}_{v_i}$ denotes the position of the center of the $i$-th vortex. This approach takes $\boldsymbol{\nu}$ and $\boldsymbol{f}_p$ as inputs. Both $\boldsymbol{\nu}$ and the contribution of defects to $\boldsymbol{f}_p$ can be obtained from Ginzburg--Landau calculations for a single vortex.

In previous work, we have shown that the superconducting--nematic coupling induces additional anisotropies in key superconducting properties, such as the vortex shape \cite{Severino2022} and vortex viscosity \cite{Menegotto2025}. In this work, we examine the vortex--columnar-defect interaction in a three-dimensional system with translational symmetry along the $c$-axis, with particular emphasis on how nematic order modifies this interaction. We perform calculations of this interaction by solving the time-dependent Ginzburg--Landau (TDGL) equations within a model featuring an $s$-wave superconducting order parameter coupled to an Ising-like nematic order parameter, suitable for systems with $C_4$ symmetry such as iron-based superconductors \cite{chow2011}. We derive the pinning force $\boldsymbol{f}_p$, as well as the components of the depinning current density $\boldsymbol{J_c} $ and the Labusch coefficient $\boldsymbol{\alpha}_L$ along the crystallographic nematic axes. 

Beyond nematic systems, collinear $d$-wave altermagnetism has been found to induce characteristic anisotropies analogous to those observed in the nematic case. Recent works have derived a Ginzburg--Landau free energy functional for such systems \cite{altermagnetic_GL} and shown that a similar rotational-symmetry-breaking term emerges, leading to elliptical Abrikosov vortices \cite{altermagnetic_vortex}. We further discuss the parallelism with the case of altermagnetic superconductors.

The work is organized as follows. In Sec. \ref{sec:TDGL}, we briefly revisit the TDGL model for nematic superconductors of Refs. \cite{Severino2022,Severino2024,Menegotto2025}. In Sec. \ref{sec:results}, we describe the numerical scheme and methodology used to evaluate pinning and depinning properties from the dynamical evolution of the vortex position and present the main results of our study. In Sec. \ref{sec:conclusions}, we summarize our findings and discuss their implications for nematicity in the superconducting phase.

\section{Time Dependent Ginzburg Landau approach to vortex dynamics}\label{sec:TDGL}

The main objective of this study is to examine how anisotropy manifests itself in the pinning and depinning dynamics of nematic superconductors within the TDGL framework. We use a minimal Ginzburg--Landau (GL) theory consisting of a complex $s$-wave superconducting order parameter $\psi$ coupled to a real nematic order parameter $\eta$ \cite{chow2011}. We have considered this model previously in Refs.~\cite{Severino2022,Severino2024,Menegotto2025}, and we refer the reader to these works for further details. The free energy associated with the complex $s$-wave superconducting order parameter $\psi$ is
\begin{equation}
\begin{split}
    F_S = \int_V \biggl[ & \alpha_{GL}|\psi|^2 + \frac{\beta_{GL}}{2}|\psi|^4 \\
        & + \frac{\hbar^2}{2m}|\boldsymbol{\mathcal{D}}\psi|^2
          + \frac{(\nabla\times\boldsymbol{A})^2}{8\pi} \biggr]\,dV,
\end{split}
\label{eq:free_energy}
\end{equation}
where $\boldsymbol{A}$ is the electromagnetic vector potential, $\alpha_{GL}$ and $\beta_{GL}$ are the temperature-dependent Ginzburg-Landau parameters and $\boldsymbol{\mathcal{D}} = -i\nabla - \frac{e}{\hbar c}\boldsymbol{A}$ is the standard covariant derivative. We define the dimensionless superconducting order parameter $\tildep$ as $\psi=\sqrt{\rho_0} \tildep$, where $\rho_0=\agl/\bgl$. 

Additionally, we introduce a nematic order parameter described by a real Ising-type scalar field $\eta$, with free energy functional
\begin{equation}\label{eq:FN}
    F_N = \int_V \Big[\gamma_2 (\nabla \eta)^2 + \gamma_3 \eta^2 + \frac{\gamma_4}{2} \eta^4 \Big]\, dV,
\end{equation}
which is coupled to the superconductivity via two terms
\begin{equation}\label{eq: FSN}
    F_{SN} = \int_V\left[\frac{\hbar}{2m}\lambda_1 \eta (|\mathcal{D}_x\psi|^2-|\mathcal{D}_y\psi|^2) + \lambda_2  \eta^2 |\psi|^2 \right] dV.
\end{equation}
While the biquadratic coupling term ($\propto \lambda_2$) can arise in general theories with multiple interacting order parameters and is therefore not specific to nematicity, the trilinear coupling ($\propto \lambda_1$) is intrinsically linked to the nematic character of $\eta$, as it explicitly breaks the in-plane $C_4$ rotational symmetry of the system down to $C_2$. The sign and magnitude of $\lambda_1$ determine the ellipticity and orientation of the vortex core, whereas those of $\lambda_2$ determine whether the nematic and superconducting orders compete or cooperate, as well as the strength of their coupling. The dimensionless order parameter $\tilde{\eta}$ is introduced through the relation $\eta = \eta_0 \tilde{\eta}$, with $\eta_0^2 = -\gamma_3/\gamma_4$. We also define dimensionless parameters $\geohat={{\lambda}_1\eta_0}/{\hbar}$, $\bichat={\lambda_2\eta_0^2}/{\agl}$ and $\Gamma_4={\gamma_4\eta_0^4}/({\agl \rho_0})$ (for more details, see Ref. \cite{Severino2022}).

For the superconductor and nematic order parameters, we adopt a standard dissipative dynamics \cite{schmid, Hohenberg-1977} derived from the total free energy functional $F = F_S + F_N + F_{SN}$, as follows
\begin{equation}\label{eq:tdgl1}
    \frac{\hbar^2}{2mD}\partial_t \psi = -\frac{\delta F}{\delta \psi^{*}} , \qquad
    \frac{\hbar^2}{2m D_n} \partial_t \eta = - \frac{\delta F}{\delta \eta}, 
\end{equation}
where $D$ and $D_n$ are diffusion constants. In addition, we need to introduce an external current density $\boldsymbol{J}$ that acts as a driving force for vortex motion. The free energy functional is then modified to include the work provided by the current source. Therefore, the dynamic equation to solve for the vector potential is (see Ref. \cite{Menegotto2025} for details)
\begin{equation}\label{eq:tdgl2}
    \frac{{\rho_n}^{-1}}{c} \partial_t \boldsymbol{A} = -c\frac{\delta F}{\delta \boldsymbol{A}}-\boldsymbol{J}.
\end{equation}
where $\rho_n$ is the normal-state resistivity, assumed isotropic for simplicity.

The explicit form of the dynamical equations for each field, as derived from Eqs. \eqref{eq:tdgl1} and \eqref{eq:tdgl2}, is provided in Ref. \cite{Menegotto2025}.
 
 There are three relevant length scales in our problem, the superconducting coherence length, $\xi^2 = {\hbar^2}/({2m|\alpha_{GL}|})$, the London penetration length, $\lambda_L^2 ={mc^2}/({4\pi e^2 \rho_0})$ and the nematic coherence length, $l_\eta^2={\gamma_2}/{|\gamma_3}|$. The relevant time scales for the dynamics of each field are given by $\tau_{r_\psi}=\frac{\xi^2}{2D}$, $\tau_{r_A}=\frac{2\pi\lambda_L^2}{\rho_nc^2}$ and 
$\tau_{r_\eta}=\frac{l_\eta^2}{2D_n}$, respectively.

We adopt the following normalization scheme: Lengths are measured in units of the London penetration depth \( \lambda_L \), while time is scaled by the relaxation time of the order parameter \( \tau_{r_\psi} \). Velocities are thus normalized by a characteristic velocity \( v_{\psi} = \lambda_L / \tau_{r_\psi} \). Magnetic fields are expressed in units of the isotropic upper critical field \( H_{c2} = \phi_0 / (2\pi \xi^2) \), current densities are given in units of the characteristic current density \( J_0 = c H_{c2} / (4\pi \lambda_L) \), and viscosities are expressed in terms of the Bardeen and Stephen coefficient $\nu_{BS} = \phi_0^2/(2 \pi \xi^2 c^2 \rho_n)$. We specify the normalization throughout and use tildes where convenient to denote dimensionless quantities.

The TDGL equations are solved numerically using pseudo-spectral methods, employing an adaptation of the \textit{Geophysical High-Order Suite for Turbulence} (GHOST) code (see Ref. \cite{ghosta,ghostb}). The simulation is performed in a periodic domain of volume $(2\pi L)^3$, assuming translational invariance along the $z$-axis. We choose the coordinate system such that the magnetic field associated with the vortex points along the $z$-axis (crystallographic $c$-axis), corresponding to a rigid vortex. The crystallographic $ab$ plane (orthorhombic axes) is aligned with the $xy$ plane, with the major principal axis of the vortex oriented along the $x$-axis for the case $\lambda_1>0$ considered here. To make this approach compatible with our simulations, we need to enforce periodic boundary conditions on each dynamical field. This is achieved by confining the superconducting order parameter within a box delimited by Superconducting--Normal (SN) interfaces, and ensuring that any current flowing through the superconductor is drained into the surrounding normal region (for details see Ref. \cite{Menegotto2025}). For the specific problem considered here, the precise form of the trapping potential and the external current distribution outside the sample do not affect the final results, provided that the vortex supercurrent remains sufficiently far from the interfaces.

Parameters used in the simulations performed in this work are listed in Table \ref{tab:values}. The ratio between the magnetic and superconducting relaxation times is chosen such that the electric field penetration length satisfies $l_E \lesssim \xi$, as considered by Schmid \cite{schmid}. The ratio between the nematic and superconducting relaxation times is selected so that the corresponding diffusion constants are comparable, while the nematic coherence lengths lie between the superconducting coherence length and the magnetic penetration depth. Finally, we set $\Gamma_4 = 1$, which yields equal homogeneous bulk values for the nematic and superconducting order parameters, $|\tilde{\psi}_v| = \tilde{\eta}_v$.

\begin{table}[htb]
    \caption{Summary of the TDGL numerical parameters used in this work,
    following Ref.~\cite{Menegotto2025}; see text and reference for further
    details and discussion.}
    \label{tab:values}
    \centering
    \begin{tabular}{lcl}
        \textbf{Parameter} & \textbf{Symbol} & \textbf{Value} \\
        Coherence length (SC)       & $\xi$             & $0.06\,L$ \\
        Coherence length (nematic)  & $l_\eta$          & $1.5\,\xi$ \\
        Penetration depth           & $\lambda_L$       & $2\,\xi$ \\
        \hline
        Relaxation time (nematic)   & $\tau_{r_\eta}$   & $2.12\,\tau_{r_\psi}$ \\
        Relaxation time (EM)        & $\tau_{r_A}$      & $0.68\,\tau_{r_\psi}$ \\
        \hline
        Grid resolution             & $N$               & $256$ \\
        Time step                   & $\Delta t$        & $9.43\times 10^{-3}\,\tau_{r_\psi}$ \\
    \end{tabular}
\end{table}

\section{anisotropic vortex interaction with columnar defects}\label{sec:results}

\subsection{Columnar defects in the Ginzburg-Landau formalism}\label{sec:cdefects}

The presence of a columnar defect can be modeled by introducing a term in the free energy that locally suppresses the superconducting order parameter,
\begin{equation}\label{eq: U defect}
    U_p = -\int _V \alpha_{GL}g_{p}(\{x-x_{p_i},y-y_{p_i}\}_{i=0,1\ldots N_p})|\psi(x,y)|^2\,dV
\end{equation}
where $g_p$ is a dimensionless function describing the spatial distribution of $N_p$ columnar defects located at $\{x_{p_i}, y_{p_i}\}_{i=1, \ldots, N_p}$. In this work, we consider a single vortex at $(x_v,y_v)$ interacting with a unique defect located at $(x_p,y_p)$, defined by a Gaussian function
\begin{equation}\label{eq: defect trap}
    g_{p}(x,y)=V_0\exp\left[-\left(\frac{(x-x_{p})^2}{2\ell^2}+\frac{(y-y_{p})^2}{2\ell^2}\right)\right]
\end{equation}
where $V_0$ is a dimensionless parameter characterizing the strength of the interaction, and $\ell$ is its characteristic length scale.

This defect induces a local suppression of the order parameter, i.e. a pinning potential and a corresponding confining force acting on the vortex. The curvature of the potential at the pinning center along each direction is commonly characterized by the Labusch coefficient $\alpha_{L,i}$. 

We proceed in two steps. First, in this section, we provide analytical estimates to gain preliminary insight into the problem. Then, in the following sections, we carry out a full numerical analysis.
 
Since $(x_p,y_p)$ corresponds to an energy minimum for the vortex, in the limit of small displacements around equilibrium, i.e., $|\boldsymbol{r}_v-\boldsymbol{r}_p|\ll \xi$, the potential can be accurately approximated by a quadratic (harmonic) form,
\begin{equation}\label{eq:U_pot_elastico}
    U_p(x_v,y_v)\approx
    \frac{1}{2}k_x(x_v-x_p)^2+\frac{1}{2}k_y(y_v-y_p)^2,
\end{equation}
where $k_x$ and $k_y$ denotes the effective spring constant associated with the linear elastic restoring force per unit length
\begin{equation}
    \boldsymbol{f}_{p} ({\boldsymbol{r}_v})
    = -\frac{1}{2\pi L_z}\,\nabla_{\boldsymbol{r}_v} U_p
    = -\frac{\boldsymbol{k}}{2\pi L_z}(\boldsymbol{r}_v-\boldsymbol{r}_p),
\end{equation}
with $\boldsymbol{k} = \mathrm{diag}(k_x, k_y)$ the pinning curvature tensor, whose diagonal elements represent the Labusch constants along the principal axes of the vortex-core if normalized per unit length of the vortex, $\alpha_{L,i} = {k_i}/({2\pi L_z})$.

A simple estimate of this parameter can be obtained in the limit of a rigid filamentary defect (point--like in the $xy$ plane) for $\ell/\xi \to 0$ and $V_0 \to \infty$, with $V_0\ell^2/\xi^2$ held finite. In this limit, the expression in Eq. \eqref{eq: defect trap} reduces to the Dirac delta function $g_{p}(x,y) = 2\pi V_0 \ell^2  \delta(x-x_{p}, y-y_{p})$. It then follows from Eq. \eqref{eq: U defect} that the pinning energy can be calculated as
\begin{equation}\label{eq:U_en_func_de_psi}
    \frac{U_p(x_v,y_v)}{L_z} = -\alpha_{GL}V_0(2\pi)^2\ell^2|\psi(x_v-x_{p},y_v-y_{p})|^2,
\end{equation}
where $\psi$ here denotes the superconducting order parameter distribution of the unperturbed, isolated vortex.

In the nematic phase, a necessary additional approximation is to consider a uniform static nematic background, which yields the expectation values $\tilnem_v^2=(1-\bichat/\Gamma_4)/(1-\bichat^2/\Gamma_4)$ and $|\tilde \psi_v|^2 = (1-\bichat)/(1-\bichat^2/\Gamma_4)$ \cite{Severino2022}. In this simplest model, the order parameter near the core can be approximated as
\begin{equation}\label{eq:corepsi}
    \bigl|\psi(\boldsymbol{r}-\boldsymbol{r}_v)\bigr|^2
    \approx
   \rho_0 |\tilde \psi_v|^2
    \left[
    \left(\frac{x-x_v}{\sqrt{2}\,R_x}\right)^2
    +
    \left(\frac{y-y_v}{\sqrt{2}\,R_y}\right)^2
    \right],
\end{equation}
where $R_i$ characterizes the effective vortex-core shape along its principal axes. 

We emphasize that, even in the non-nematic case, $R$ does not necessarily coincide with the nominal GL coherence length $\xi$. Because the vortex structure is determined by the solution of the coupled equations, its shape is affected by the magnetic field, introducing a dependence on $\kappa$. We can determine $R$ independently from the order-parameter profile in the vortex core by numerically solving the static GL equations for an isolated, infinitely long vortex with cylindrical symmetry. For $\kappa=2$, this yields $R\approx 1.05\,\xi$ (see the Supplementary Material for details), consistent with the subsequent TDGL calculations. In the nematic case, the situation is even more complex, as the coupling parameters also come into play. Thus, the exact value of $R_i$ must be determined by numerically solving the TDGL equations for each set of parameters, and will provide the actual quantity that can be used to compare with experimentally observed vortex anisotropies.

Substituting expression (\ref{eq:corepsi}) into Eq.~\eqref{eq:U_en_func_de_psi} and matching the result to the harmonic approximation in Eq.~\eqref{eq:U_pot_elastico}, we obtain the following estimate for the Labusch coefficient in the non-nematic isotropic phase,
\begin{equation}\label{eq:est_labush}
\alpha_L^* := \frac{H_c^2}{2}\, V_0\, \left(\frac{\ell}{R}\right)^2,
\end{equation}
where $H_c^2 = 4\pi\agl^2/\bgl$ is the standard thermodynamic critical field. The generalization to the nematic case yields
\begin{equation}\label{eq:labush_est}
   {\alpha_{L,i}} \approx \alpha_L\,\left(\frac{R}{R_i}\right)^2|\tilde \psi_v|^2.
\end{equation}

In the uniform nematic approximation, the coherence lengths become dependent on the nematic parameters according to
\begin{equation}
    \xi_\gtrless^2 = \frac{1 \pm  \geohat\tilnem_v}{1-\bichat \tilnem_v^2} \xi^2,
\end{equation}
where the subscripts $\gtrless$ denote the major and minor axes of the elliptical vortex core, respectively. Assuming, within the analytical approach, that $R_\gtrless$ scale with the corresponding coherence lengths, we can estimate the vortex ellipticity to first approximation using the following aspect-ratio measure \cite{Menegotto2025},
\begin{equation}\label{eq: aspect ratio}
a_R=\frac{R_{>}}{R_{<}}\sim\frac{\xi_{>}}{\xi_{<}}=\sqrt{\frac{1+|\hat{\lambda}_1 \tilde{\eta}_v|}{  1-|\hat{\lambda}_1 \tilde{\eta}_v|}},
\end{equation}  
which is determined primarily by $\lambda_1$, but also depends on $\lambda_2$ through $\tilde{\eta}_v$. 

We therefore proceed with our analytical model using this approximation for the vortex ellipticity. From Eq. \eqref{eq:labush_est}, we then expect the Labusch constant for displacements along the principal axes ($\gtrless$) of the vortex core to scale qualitatively as
\begin{equation}\begin{aligned}\label{eq:labush_ani}
   {\alpha_{L,>}} &\approx
    \frac{1}{2}\alpha_{L,0}(1+a_R^{-2}), \\  {\alpha_{L,<}} &\approx
    \frac{1}{2}\alpha_{L,0}(1+a_R^{2}),
\end{aligned}\end{equation}
where $\alpha_{L,0} \approx (1-\bichat\tilnem^2_v)|\tilde \psi_v|^2\alpha_L$ is the isotropic ($a_R=1$) Labusch constant, which accounts for the renormalization of the free energy due to the biquadratic coupling. We then quantify the Labusch anisotropy as
\begin{equation}\label{eq:deltaLabush}
    \Delta\alpha_L = \frac{\alpha_{L,>}}{\alpha_{L,<}}  \approx  \frac{1}{ a_R^2},
\end{equation}
which, within this simplified approach, predicts that the entire pinning anisotropy is accounted for by the vortex-core deformation encoded in $a_R$. 

Similarly, the depinning critical current density, $\boldsymbol{J}_c$, can be estimated by assuming that the pinning potential remains harmonic up to the depinning displacement. The linear approximation is then extrapolated to the characteristic vortex--defect interaction length, assumed to be of the order of the core size. In the non-nematic case, this yields 
\begin{equation}\label{eq:est_jp}
    J_c^*:=\frac{c}{\Phi_0} \alpha_L^*R.
\end{equation}
Employing the anisotropic Labusch constants, $\alpha_{L,i}$, together with the corresponding core dimensions, $R_i$, in the nematic case this estimate takes the following form for applied currents along the principal axes ($\gtrless$),
\begin{equation}\begin{aligned}
{J_{c,>}} \approx \frac{c}{\Phi_0} \alpha_{L,<}R_< &\approx
    \frac{1}{\sqrt{2}}J_{c,0}\sqrt{1+a_R^{2}},\\ 
   {J_{c,<}} \approx \frac{c}{\Phi_0} \alpha_{L,>}R_>&\approx
    \frac{1}{\sqrt{2}}J_{c,0}\sqrt{1+a_R^{-2}},  
\end{aligned}\end{equation}
where $J_{c,0} \approx \sqrt{1-\bichat\tilnem^2_v} \,|\tilde \psi_v|^2J_c$ is the isotropic depinning current density affected by the biquadratic coupling.

The depinning current anisotropy is therefore computed as
\begin{equation}\label{eq:deltaJc}
    \Delta J_c = \frac{J_{c,>}}{J_{c,<}} \approx  a_R.
\end{equation}

These quantities provide estimates of the pinning properties under two important assumptions. First, we assume a filamentary columnar defect. Second, and more importantly, we assume a spatially uniform nematic order parameter. The latter assumption is not consistent with the free energy in Eqs. \eqref{eq:FN} and \eqref{eq: FSN}, since the nematic order parameter should generally respond to the presence of the vortex and the defect. Consequently, this expression can provide a reasonable estimate only in the limit of a very rigid nematic order parameter, $\gamma_2 \rightarrow \infty$. 

In the more general case considered in our numerical calculations, where $\eta(\boldsymbol{r})$ is a dynamical order parameter, the exact dependence of the pinning force and potential on the coupling parameters must be determined numerically. Similarly, the effective vortex ellipticity is expected to exhibit the same qualitative dependence as in Eq.~\eqref{eq: aspect ratio}, but its actual value must be determined by solving the full equations, as it depends on both the magnetic and nematic fields and, in particular, on the parameters $\lambda_L$, $l_\eta$, $\lambda_1$, and $\lambda_2$. Moreover, because the three fields $(\psi,\eta,\boldsymbol{A})$ are coupled and vary spatially near the vortex, the observed core anisotropy also depends on how the vortex dimensions are defined. A practical choice is to determine $R_>$ and $R_<$ from the constants characterizing the recovery of the superconducting order parameter, $|\psi|^2(r)$, along each direction (see SM). Far from the core, the anisotropy of the uniform problem, given by Eq.~\eqref{eq: aspect ratio}, is expected to be gradually recovered. However, characterizing the pinning requires the anisotropy near the vortex core. As an order-of-magnitude reference, reported STM images of elliptical vortices in FeSe \cite{putilov2019} show an aspect ratio of $ a_R \approx 1.7$.

In this work, we are therefore interested in a numerical determination of the anisotropic Labusch coefficient and depinning current density for nematic superconductors via {\em dynamical} calculation using the TDGL formalism. Since our focus is restricted to the anisotropic characterization of the vortex-defect interaction induced by nematicity, we fix the columnar defect size at $\ell = 0.25 \,\xi$. For the pinning potential amplitude, we set $V_0 = 1$ (fast dynamics) to demonstrate the method, and $V_0 = 1/4$ (slow dynamics) for our final simulations. These parameter choices are not expected to fundamentally alter the underlying anisotropic behavior.

\subsection{Depinning dynamics}\label{sec:depinning}

\begin{figure*}[tp]
      \includegraphics[width=0.65\textwidth]{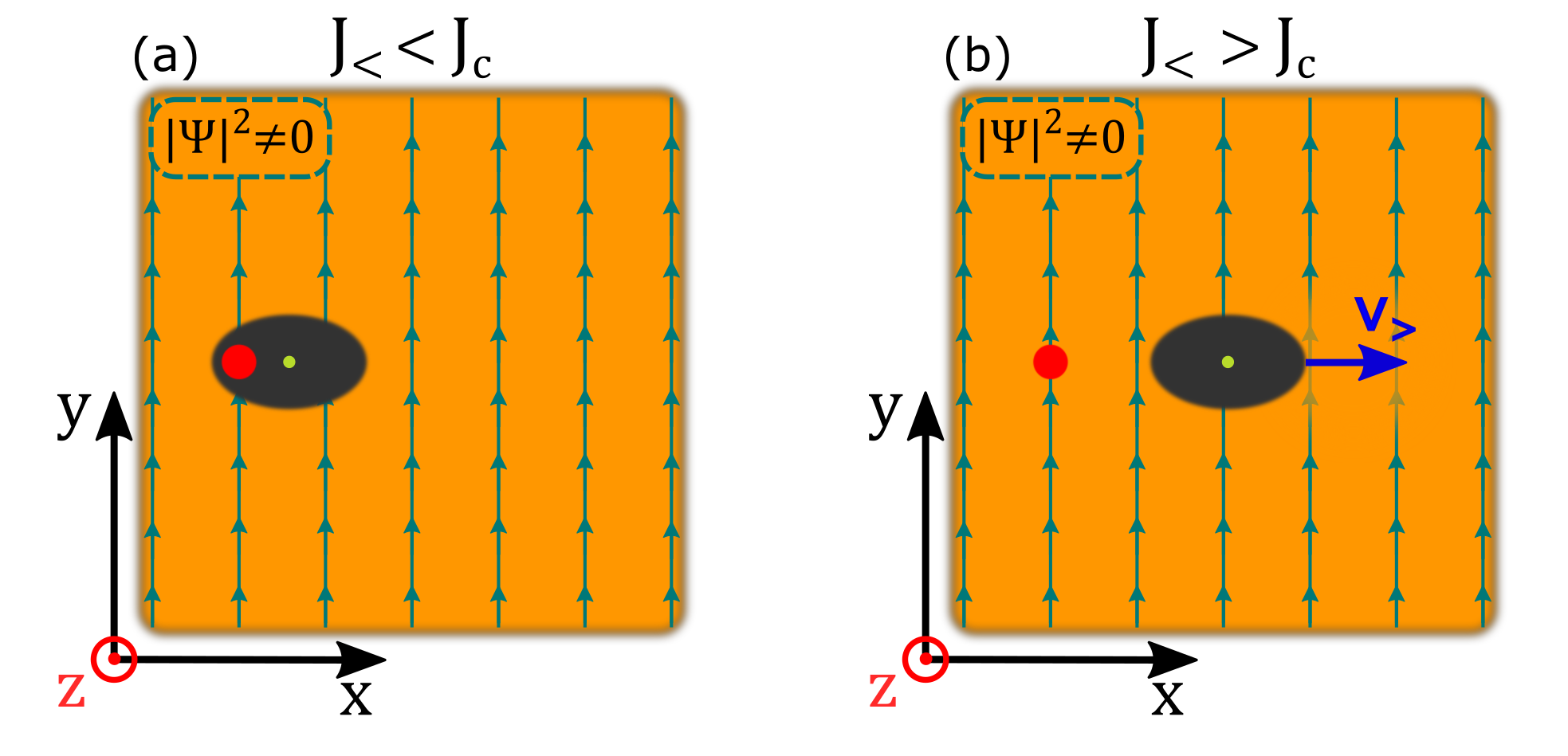}
 \caption{Schematic of the vortex depinning dynamics for an applied current flow (shown as green arrows) aligned with one of the nematic axes (the shorter axis in this example). For $J < J_c$, the vortex core (represented by the gray ellipse with a yellow dot at the center) is trapped within the pinning potential (in red). Instead, for $J > J_c$, the vortex escapes the pinning center and asymptotically reaches a flux flow regime with velocity $v_{ff}$. The magnetic field of the vortex points outward from the plane of the screen.}
   \label{fig:scheme_depinning}
\end{figure*}

In this section, we investigate the depinning dynamics using the minimal GL model introduced in Sec.~\ref{sec:TDGL} and the pinning potential introduced in Sec.~\ref{sec:cdefects}. The initial conditions are chosen such that, after a short transient, an isolated elliptical vortex carrying a single magnetic flux quantum, $\phi_0$, becomes pinned at the center of the simulation domain. A uniform external current density $\boldsymbol{J}$, is then applied to induce the Lorentz-like driving force acting on the vortex. The direction of $\boldsymbol{J}$ is chosen along one of the orthorhombic axes so that the resulting vortex motion occurs along the orthogonal principal axis of the elliptical vortex core (see Ref.~\cite{Menegotto2025}), as schematically shown in Fig.~\ref{fig:scheme_depinning}.

The critical depinning current density, $J_{c,i}$, is a vector whose components are defined as the minimum applied currents required for the vortex to escape from the effective pinning potential along the corresponding crystallographic axes. Therefore, for each direction, when $J > J_c$, the vortex depins and eventually reaches the flux-flow regime. In contrast, when $J < \ J_c$, the vortex remains trapped by the defect and relaxes to an equilibrium position that is only slightly displaced from the defect center. To characterize the vortex dynamics, we employ a vortex-tracking algorithm that follows the time evolution of the vortex-core position.

Using the dimensionless quantities denoted by tildes, as described in Sec.~\ref{sec:TDGL}, Eq. \eqref{eq:dinmol} for the effective vortex dynamics of a single elliptical vortex interacting with a columnar defect and displacing in one of their principal axes, namely $i=\lbrace x,y\rbrace$, is reduced to
\begin{equation}\label{eq:adim_dinmol}
    0 = -\Sigma\frac{\nu_i}{\nu_{BS}}   \frac{d\tilde r_i}{d\tilde t} + \mathcal{F}_{p,i}(\tilde r_i) + \epsilon_{ij}\frac{J_j}{J_0}
\end{equation}
where $\epsilon_{ij}$ is the Levi-Civita tensor (indicating that the force and velocity are perpendicular to the current), and we defined $\Sigma := 2{\tA}/{\tpsi}$\footnote{We note for the reader that the factor of 2 in the definition of $\Sigma$ arises from the convention adopted for the characteristic times. Since time in Eq. \ref{eq:adim_dinmol} is dimensionless, this factor can be absorbed through a consistent redefinition of $\tau_{r_\psi}$ and $\tau_{r_A}$.} and $\mathcal{F}_{p} := f_p/(\lambda_LH_c^2)$ as the dimensionless force acting on the vortex due to the pinning potential, which for small displacements from the pinning center can be approximated as
\begin{equation}
    \mathcal{F}_{p,i}(\tilde r_i-\tilde r_p) \simeq -\frac{\alpha_{L,i}}{H_c^2} (\tilde r_i-\tilde r_{p})
\end{equation}

\begin{figure*}[tp]
    \includegraphics[width=0.7\textwidth]{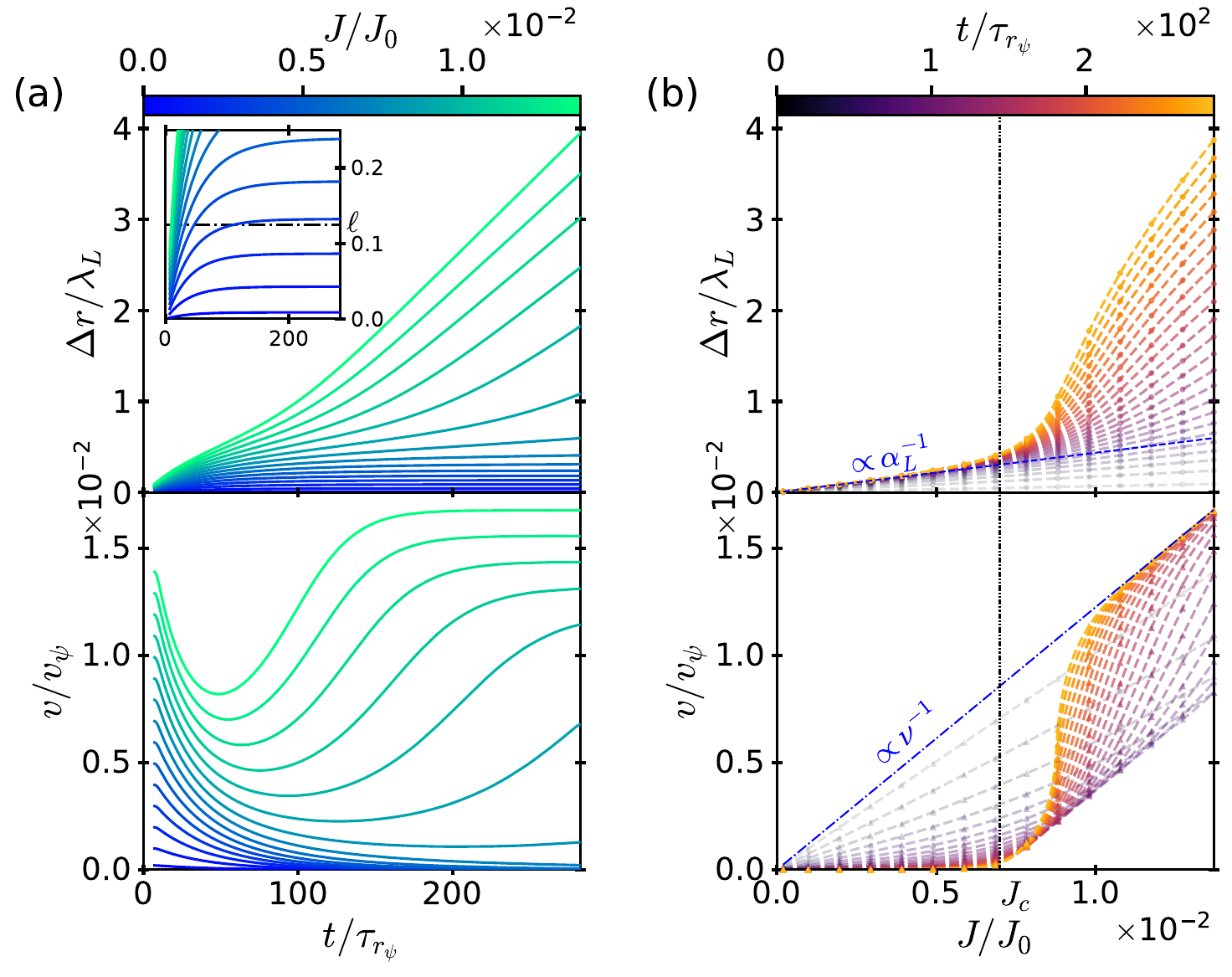}
    \caption{Vortex displacement evolution in the absence of nematic coupling ($\lambda_1=\lambda_2=0$) with $V_0=1$. The external current is applied along the $\hat{y}$ direction, while the vortex magnetic flux is oriented along $\hat{z}$; consequently, the vortex moves along the $\hat{x}$ direction. (a) Vortex displacement, $\Delta r$, and velocity, $v$, as a function of time $t$ for different applied current densities $J$ (color gradient). The inset shows an enlarged view of $\Delta r$ for the lowest current densities. (b) Vortex displacement and velocity as a function of the applied current $J$ at different times $t$ (color gradient). Dashed lines are guides to the eye.}
    \label{fig:depinning_tray}
\end{figure*}

For simplicity, we first illustrate the method for the axially symmetric, non-nematic case with fast dynamics ($V_0=1$). The analysis is then generalized to the nematic case, with the vortex moving along the principal axes of the elliptical core. In Fig.\ref{fig:depinning_tray}a, we show examples of vortex-core trajectories and the different dynamical regimes that can appear. Without loss of generality, in these examples the current is applied along the $\hat{y}$ direction, such that the force and velocity are directed along $\hat{x}$. The upper panel displays the vortex displacement as a function of time $\Delta r(t)$ for different external currents $J$ (indicated by the color gradient), while the lower panel shows the corresponding velocities $v(t)$. For a fixed current density $J<J_c$, the position $r(t)$ converges to an equilibrium value at which the restoring force exerted by the defect balances the external driving force, resulting in $v\approx 0$. In contrast, for $J>J_c$, the vortex displacement $\Delta r(t)$ increases with time and eventually reaches a steady flux-flow regime characterized by a constant drift velocity $v_{\mathrm{ff}}$.

Figure \ref{fig:depinning_tray}b illustrates these dynamical regimes from a complementary perspective. In the upper panel, we plot the vortex displacement as a function of the applied current density $\Delta r(J)$ at several fixed times (indicated by the color scale). For $J<J_c$, all curves collapse onto a single approximately linear dependence on $J$, reflecting the fact that the vortex remains confined by the defect and approaches a well-defined equilibrium position. In this linear sector $\Delta \tilde r(J) \cong \left({\alpha_L/H_c^2}\right)^{-1} \tilde J$ with the slope given by the inverse of the Labusch constant. Above the depinning threshold, $J>J_c$, the curves progressively separate with increasing time, indicating that the vortex position grows without bound. The lower panel shows the corresponding vortex velocity. In this case, a clear crossover occurs at $J=J_c$, below the threshold the velocity tends to zero at long times, whereas above it the velocity approaches the steady flux-flow value. At sufficiently long times, the depinned velocity curves converge toward an approximately linear dependence on the driving current density $\tilde v(J) \cong (\Sigma \tilde\nu)^{-1} \tilde J$, with the slope given by the inverse of the vortex viscosity coefficient.

From the time dependence of the position $r_i(t)$ and velocity $v_i(t)$, we obtain the velocity as a function of position, $v_i(r_i)$, for each applied external current density. Then, using Eq. \eqref{eq:adim_dinmol}, we are able to compute 
\begin{equation}
   - \mathcal{F}_{p}^{(\nu_i,\,J)}(r_i) = \epsilon_{ij}\frac{J_{j}}{J_0} -\Sigma\frac{\nu_i}{\nu_{BS}}  \frac{v_i(r_i)}{v_\psi},
\end{equation}
and reconstruct the interaction force between the pinning center and the vortex from the vortex dynamics itself. 

Notice, however, that this procedure requires an additional input: the viscous drag coefficient along the direction of interest, $\nu_i$. One possible strategy, as employed in Ref.~\cite{Menegotto2025}, is to determine this coefficient from the pure flux-flow dynamics. Here, instead, we adopt a different approach that allows us to obtain an exact value of the viscosity directly from the complete time evolution of the vortex-core position, without requiring additional simulations.

\begin{figure}[htbp]
      \includegraphics[width=0.8\columnwidth]{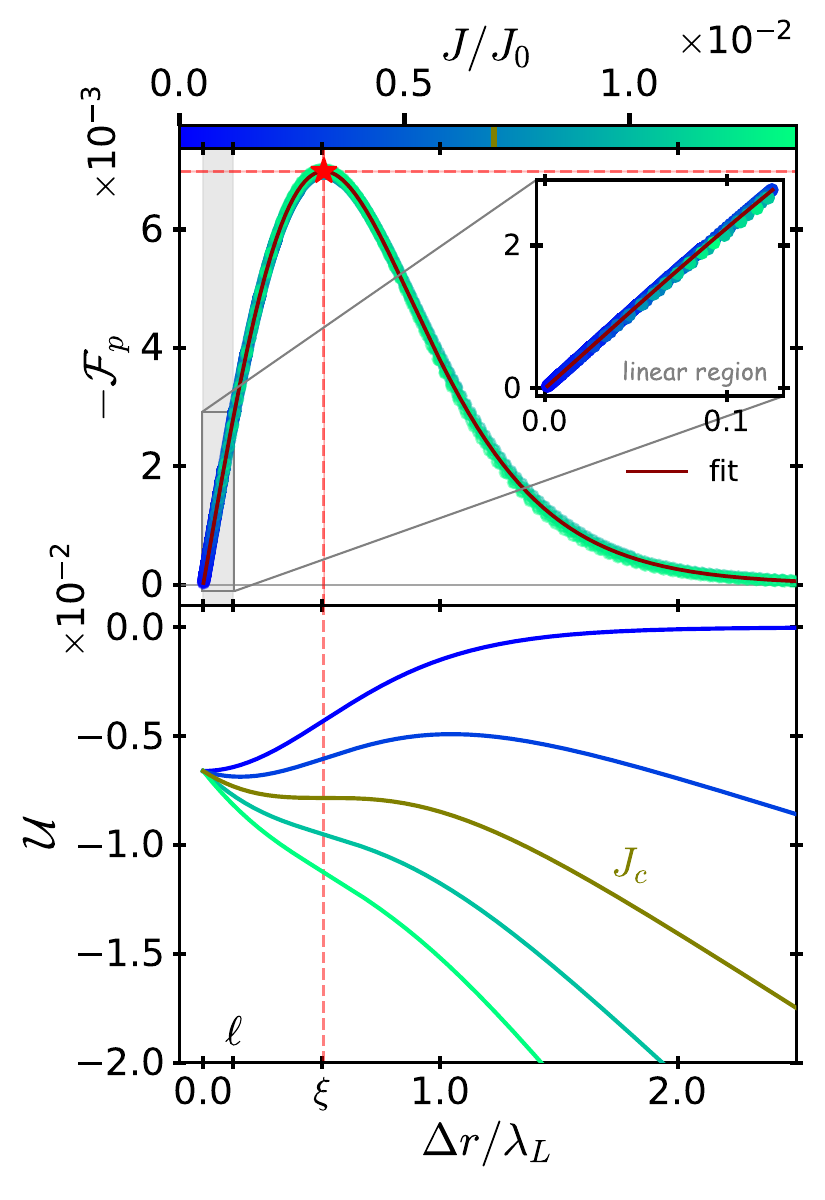}
 \caption{Dimensionless pinning force $\mathcal{F}_p(\Delta r)$ acting on the vortex (main curve in the upper panel and harmonic region in the inset) and effective potential energy $\mathcal{U}=\mathcal{U}_p-\tilde{J}\Delta\tilde{r}$ (lower panel), obtained from the vortex dynamics at increasing applied currents (color gradient). Results correspond to the non-nematic case ($\lambda_1=0$ and $\lambda_2=0$) with $V_0=1$. All the $\mathcal{F}_p^{(J)}(\Delta r)$ curves collapse for $\nu \approx 0.60\,\nu_{\mathrm{BS}}$, consistent with the results reported in Ref.~\cite{Menegotto2025}. From the fit to the interaction force (dark red line), we extract for this particular case $\alpha_L \approx 0.023\,H_c^2$ and $J_c \approx 7.0 \times 10^{-3}\,J_0$.}
 \label{fig:pinforce}
\end{figure}

Since the pinning force $\mathcal{F}_{p}^{(\nu_i,\,J)}(r_i)$ is expected to be independent of the viscous drag and the applied current, when introducing the correct value of $\nu_i$, it should collapse onto a single curve as a function of the position for all the applied currents. Therefore, $\nu_i$ must be chosen such that all force profiles $\mathcal{F}_{p}^{(\nu_i,\,J)}(r_i)$ converge to a unique function $\mathcal{F}_{p}(r_i)$. On the other hand, $\nu_i$ can be  fixed by requiring that $\mathcal{F}_{p}(r_i)$ vanishes for sufficiently large displacements, where the vortex is no longer influenced by the pinning potential. This provides a self-consistent determination of $\nu_i$, yielding values that can be directly compared with those obtained by the dynamical method proposed in Ref.~\cite{Menegotto2025}. For example, from the data shown in Fig. \ref{fig:pinforce}, we obtain $\nu \approx 0.60\,\nu_{\mathrm{BS}}$, which is consistent with the results reported in this reference.

The depinning current is then obtained from the driving force required to shift the vortex equilibrium position to the point at which the pinning force reaches its absolute maximum value. Depinning occurs when the external drive exceeds the maximum restoring force, namely when $J/J_0 > (-\mathcal{F}_p)^{\max}$. Consequently, the depinning current density is given by
\begin{equation}
    J_c = J_0\,(-\mathcal{F}_p)^{\max}
\end{equation}

In Fig. \ref{fig:pinforce}, we show an example of the dimensionless vortex--defect interaction force, $\mathcal{F}_p$, as a function of the distance between the defect and the vortex center for the non-nematic case. We describe the interaction energy using the function proposed in Ref. \cite{Severino2024} for the vortex--domain wall interaction,
\begin{equation}\label{eq:int_energy}
\mathcal{U}_p(u) = \frac{{\varepsilon_0}}{{1+ c_1 \sinh^2(u)}},
\end{equation}
where $u = \tilde{r}/c_2$, and $\lbrace\varepsilon_0,c_1,c_2\rbrace$ are dimensionless fit parameters that characterizes the effective amplitude and range of the interaction. Here, $\varepsilon_0 = E_0/(H_c^2\lambda_L^2)$, with $E_0<0$ denoting the minimum interaction energy per unit length of the vortex trapped by the defect potential. We then fit the force data using  
\begin{equation}
    \mathcal{F}_p=-\nabla_{\tilde r}\,\mathcal{U}_p=\varepsilon_0\frac{c_1 }{c_2}\frac{\sinh(2u)}{(1+c_1 \sinh^2(u))^2},
    \label{eq:force_pinning_fit}
\end{equation}
obtaining excellent agreement with the numerical results (red line in Fig.~\ref{fig:pinforce}).

The maximum pinning force $(-\mathcal{F}_p)^{\max}$ and its associated uncertainty are estimated numerically from the fitted interaction profile. On the other hand, the Labusch constant can be obtained from the slope of the fitting function in Eq. \eqref{eq:force_pinning_fit} within the linear regime ($u\ll1$), as $\alpha_L =\left(\frac{2|\varepsilon_0| c_1}{c_2^2}\right)H_c^2$. 

We proceed in a similar way for the nematic case, where we align the major axis of the elliptical vortex core along the $x$ direction, as shown in Fig. \ref{fig:scheme_depinning}. We then apply currents so that the vortex moves either along the $x$ or the $y$ direction. By fitting the resulting data using Eq. \eqref{eq:force_pinning_fit}, we determine the Labusch coefficients and the depinning forces associated with each direction.

We are primarily interested in the dependence of the Labusch constant and the depinning force on the vortex-core ellipticity, mainly controlled by $\lambda_1$, and on the biquadratic coupling $\lambda_2$, which determines the effective coherence length as well as the degree of competition or cooperation between the order parameters.

\begin{figure}[htbp]
    \includegraphics[width=0.8\columnwidth]{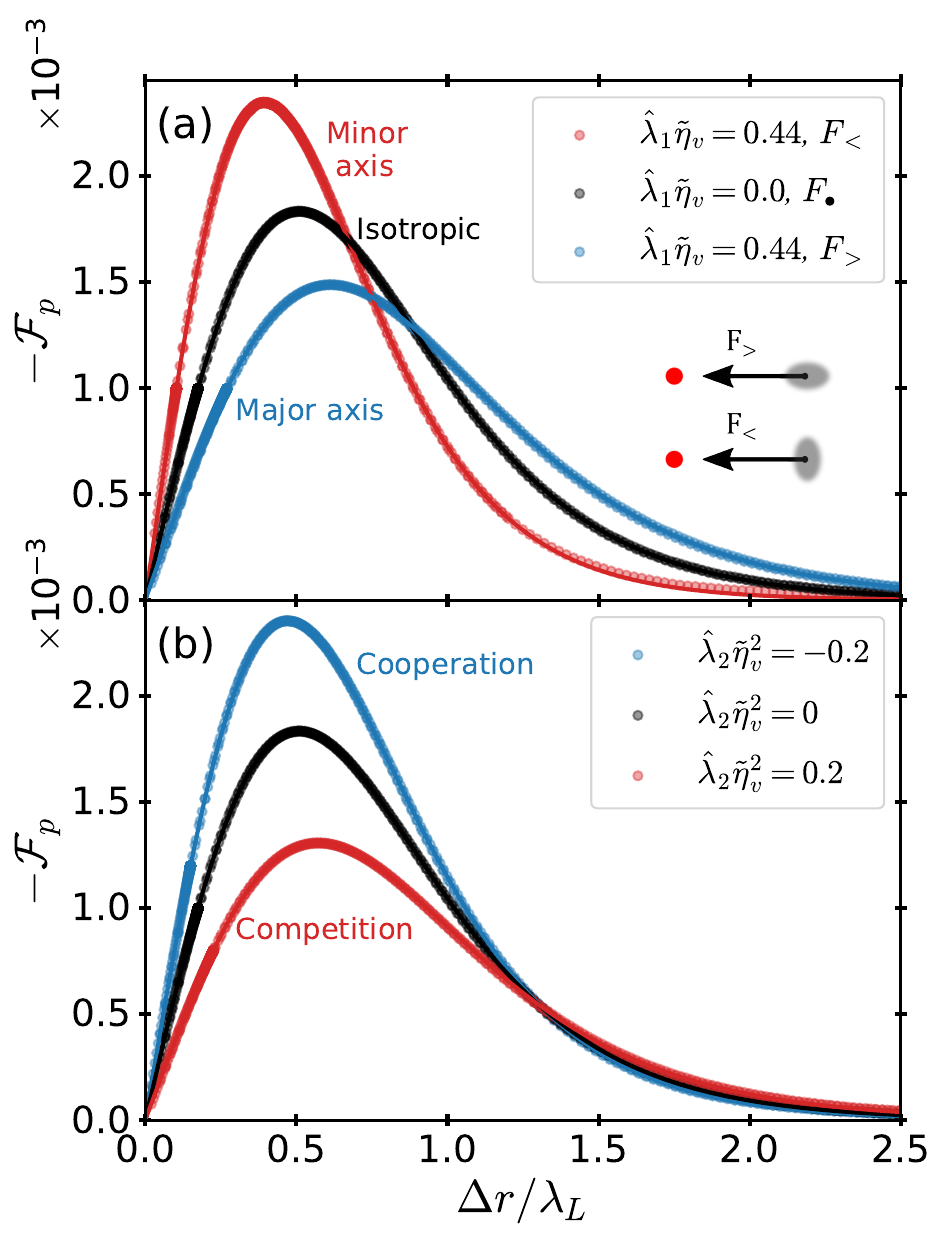}
    \caption{
     Cross-sectional profiles of the pinning force, $\mathcal{F}_p$, with $V_0=1/4$. Solid lines correspond to the fit
     . (a) Force profiles for vortex displacements along the principal axes for anisotropic ($\lambda_1= 0.44$) and isotropic ($\lambda_1=0$) vortex cores, with $\lambda_2=0$ in all cases. (b) Profiles for different values of the biquadratic coupling with $\lambda_1 =0$, showing the effect of competitive ($\lambda_2 > 0$) and cooperative ($\lambda_2 < 0$) superconducting-nematic coupling.}
    \label{fig:pinforce_profiles}
\end{figure}

In Fig. \ref{fig:pinforce_profiles}, we illustrate with examples the influence of the nematic couplings ($\lambda_1$, $\lambda_2$) on the pinning force, $\mathcal{F}_p$. In panel (a), we compare the force profiles for vortex displacement along the major and minor axes of the elliptical core with the one obtained in the isotropic case. Panel (b) illustrates how the sign of the biquadratic coupling $\lambda_2$ affects these interaction profiles. 

We can see from the examples shown in Fig. \ref{fig:pinforce_profiles}a, that the trilinear coupling term ($\propto \lambda_1$) induces a pronounced anisotropy in the vortex--defect interaction. Specifically, the interaction becomes shorter-ranged but stronger along the direction of the vortex-core minor axis, whereas it becomes longer-ranged and weaker along the major axis. In contrast, the biquadratic coupling term ($\propto \lambda_2$) mainly modifies the overall amplitude of the pinning force.

\begin{figure*}[tp]
    \includegraphics[width=1.0\textwidth]{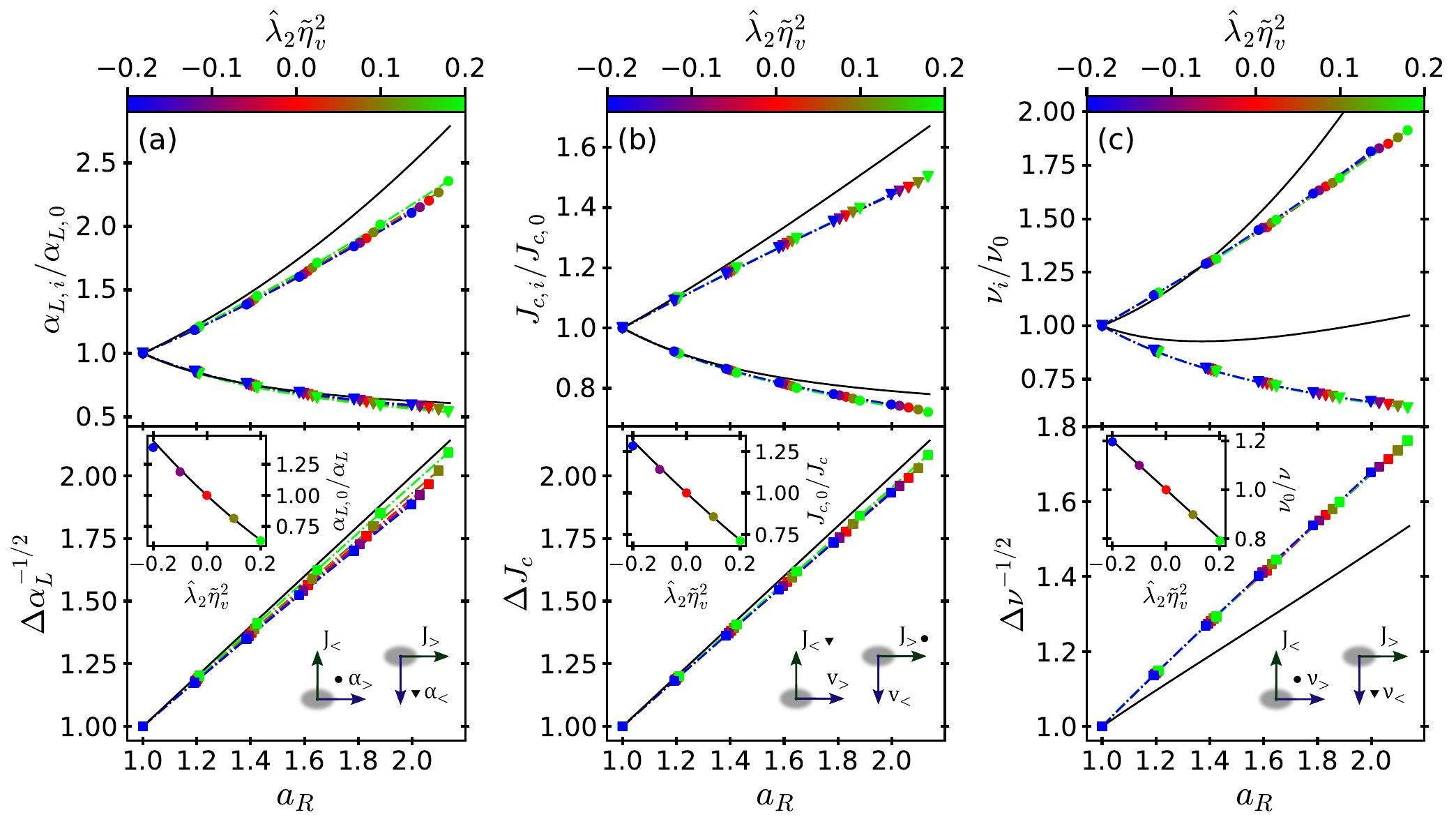}
    \caption{(a) Labusch coefficients, (b) Depinning critical current densities, and (c) viscosities as functions of the  vortex-core aspect ratio, $a_R$, for various values of the biquadratic coupling $\lambda_2$ (color scale), with $V_0 = 1/4$. The upper panels show the values corresponding to the two principal axes of the elliptical vortex core (\textbullet: major axis $>$; {\scriptsize$\blacktriangledown$}: minor axis $<$). All results are normalized by their values in the isotropic nematic case ($\lambda_1=0$), shown in the insets as functions of $\lambda_2$, normalized to the corresponding non-nematic numerical values, $\alpha_L$ and $J_{c}$. The lower panels display the anisotropy of each quantity ({\tiny $\blacksquare$}), defined as $\Delta X=X_>/X_<$. The solid black lines correspond to the analytical approaches (see text), while the dashed lines serve as guides to the eye.}
    \label{fig:res_depinning_rescaled}
\end{figure*}

In Fig. \ref{fig:res_depinning_rescaled} panels, we present the corresponding Labusch constants, $\alpha_{L,i}$ (a), depinning current densities, $J_{c,i}$ (b), and viscosities, $\nu_{i}$ (c), extracted from the analysis of the pinning force $\mathcal{F}_p$. The main panels show the dependence of these quantities, together with their anisotropies, on the effective vortex-core aspect ratio $a_R$, for different values of $\lambda_2$. For each set of parameters, the value of $a_R$ was estimated numerically near the vortex core from the spatial distribution of the superconducting order parameter obtained by solving the TDGL equations in the absence of the CD. To facilitate the comparison, the results are normalized by the corresponding isotropic nematic values, $\alpha_{L,0}$, $J_{c,0}$, and $\nu_{0}$, obtained for $a_R=1$ at each value of $\lambda_2$. The insets display the dependence of $\alpha_{L,0}$, $J_{c,0}$ and $\nu_{0}$ on $\lambda_2$, normalized by their corresponding non-nematic values, obtained for $\lambda_1=\lambda_2=0$. 

For the Labusch coefficients and critical current densities, we compare our numerical results with the analytically estimated dependencies obtained from the simple model described in Sec.~\ref{sec:cdefects}, shown as solid black lines in panels (a) and (b) of Fig.~\ref{fig:res_depinning_rescaled}. For the viscosities, we compare our results with the analytical Hao--Clem model \cite{hao1991} for an intrinsically anisotropic superconductor (further details are provided in Ref.~\cite{Menegotto2025} and in the SM), shown as a solid black line in panel (c).

Overall, despite its simplicity, we see that the analytical approach qualitatively captures some of the trends observed in the simulations. Although quantitative differences remain, they are reasonable given the approximations involved. In particular, we find that the non-nematic values differ from the analytical estimates given by Eqs.~\eqref{eq:est_labush} and \eqref{eq:est_jp}, with $\alpha_L \simeq 0.78\,\alpha_L^{*}$ and $J_c \simeq 0.47\,J_c^{*}$.

Remarkably, our simulations show that, when plotted as functions of the actual anisotropy $a_R$, both $\Delta\nu$ and $\Delta J_c$ are independent of the biquadratic coupling, in agreement with the analytical estimate in Eq.~\eqref{eq:deltaJc}. This collapse indicates good agreement between the data and the model and supports our measure of the vortex shape anisotropy, $a_R$. By contrast, the data do not collapse when plotted against the aspect ratio estimated analytically from Eq.~\eqref{eq: aspect ratio} (see the SM for details). The Labusch coefficients, however, retain a weak dependence on $\lambda_2$ even when plotted as functions of the numerically estimated $a_R$, as shown more clearly in the lower panel of Fig.~\ref{fig:res_depinning_rescaled}(a). We discuss this dependence in greater detail in the following section.

\subsection{Pinning dynamics}\label{sec:pinning}

In this section, rather than focusing on the escape dynamics from the pinning potential, we investigate the opposite case: how the vortex relaxes toward the pinning center. Specifically, we examine the trajectory followed by the vortex as it is captured by the pinning site. 

\begin{figure*}[ht]
      \includegraphics[width=0.8\textwidth]{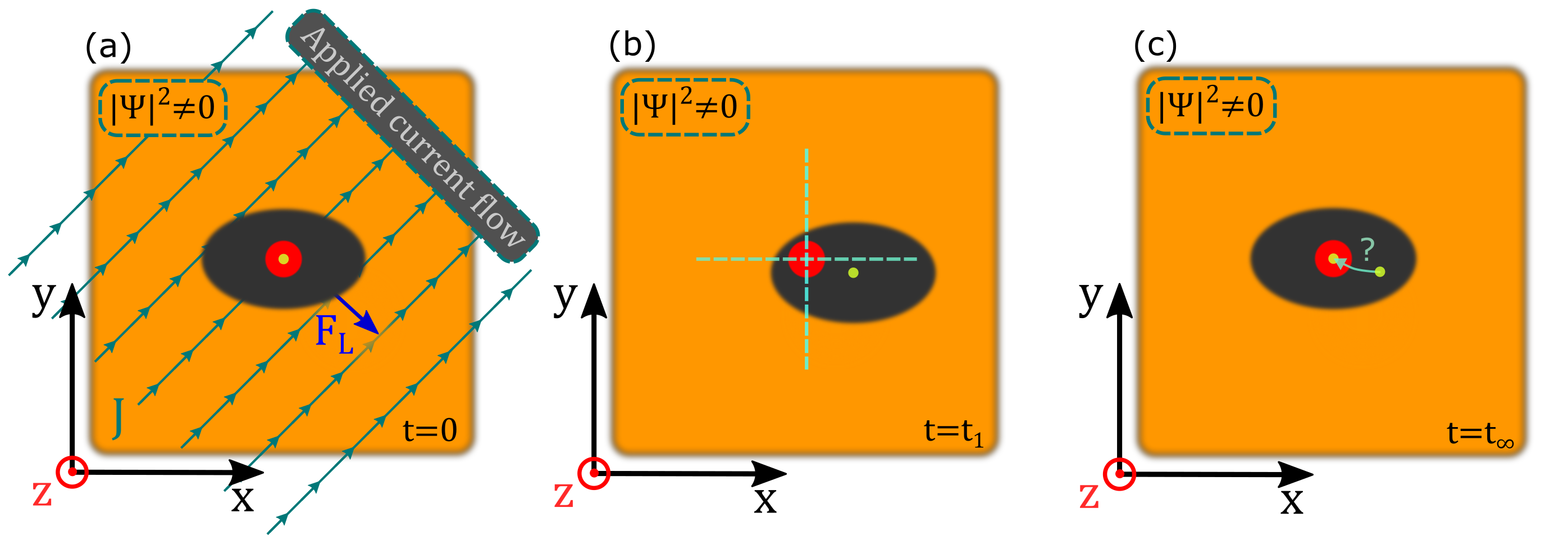}
 \caption{Schematic of the vortex pinning protocol. (a) At $t=0$, an external current density is applied, misaligned with the orthorhombic axes. This current exerts a driving force on the vortex (grey ellipse with a yellow center), displacing its core from the pinning center (red dot). (b) At $t=t_1$, the applied current is switched off while the vortex remains within the range of the pinning potential. The vortex is then subject only to the pinning restoring force, eventually returning to its equilibrium position at $t=t_\infty$, as shown in (c). We focus on the relaxation dynamics, specifically the vortex core trajectories during the transition from state (b) to state (c). In the scheme, the initial and final vortex positions are marked by yellow dots, while the cyan arrow and question mark indicate the trajectory between them.}
 \label{fig:scheme_pin}
\end{figure*}

We choose an initial condition in which the vortex is displaced from the defect but remains close enough to be attracted to it. To do so, we employ the following procedure, schematized in Fig. ~\ref{fig:scheme_pin},  which was found to be the most adequate for our simulation setup: {\footnotesize (1)} As in the previous case, we start at $t=0$ from an initial condition where the vortex is pinned at the center of the defect. {\footnotesize(2)} Then, we apply a uniform external current density $\boldsymbol{J}$ chosen to form an angle of $45^\circ$ with respect to the orthorhombic axes, with magnitude close to the depinning threshold $J_c$. {\footnotesize (3)} After a short evolution time, $t = t_1$, and before the vortex escapes from the pinning region (depinning), the external current is switched off. {\footnotesize (4)} We then focus on the subsequent dynamics of the vortex center of mass as it relaxes back toward the pinning center. By tracking the vortex position in time, we obtain its trajectory.

Assuming that the vortex starts at an arbitrary position within an approximately harmonic trapping potential, once the external driving force (i.e., the applied current $\boldsymbol{J}$) is switched off, its relaxation back to the equilibrium position set by the pinning center is governed by
\begin{equation}
    \boldsymbol{\nu}\,\frac{d\boldsymbol{r}}{dt}  
    \approx -\boldsymbol{\alpha}_L\,(\boldsymbol{r}-\boldsymbol{r}_p),
\end{equation}
where $\boldsymbol{\nu}$ and $\boldsymbol{\alpha}_L$ are diagonal tensors describing, respectively, the viscous drag and the curvature of the pinning potential. Consequently, each Cartesian component relaxes exponentially according to a relaxation frequency, $\omega_i = \alpha_{L,i}/\nu_i$. Defining $\tilde{\omega}_i = \omega_i/\omega_0$ as the dimensionless frequency, where $\omega_0 := H_c^2/\nu_{{BS}}$, the equation of motion becomes
\begin{equation}\label{eq:pindin}
    \tilde r_i(\tilde t)\approx\tilde r_{0i}\,e^{-(\tilde\omega_i/\Sigma)\tilde t}.
\end{equation}
This dynamic gives rise to non-linear trajectories in the form of a power law, 
\begin{equation}\label{eq:beta}
    r_<=r_{0,<}\, \left(\frac{r_>}{r_{0,>}}\right)^{\beta},
\end{equation}
where
\begin{equation}
\beta={\omega_<}/{\omega_>}=\frac{\alpha_{L,<}}{\alpha_{L,>}} \frac{\nu_>}{\nu_<}
\end{equation}
is the ratio of the relaxation frequencies along the two directions and provides a simple parameter for quantifying the combined effects of viscosity and pinning anisotropies on vortex dynamics. 

\begin{figure}[htbp]
    \includegraphics[width=1.0\columnwidth]{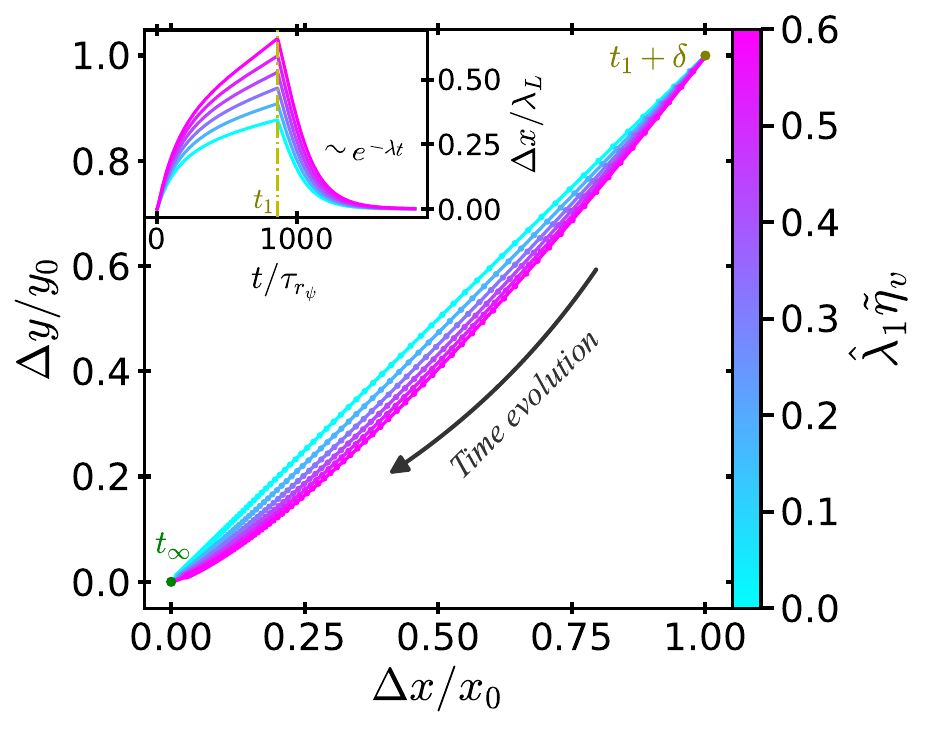}
    \caption{Vortex-core trajectories during pinning dynamics for increasing ellipticity (color gradient) with $\lambda_2=0$. The curves are normalized using the vortex-core displacement at a short time $\delta \approx 5\tau_{r_\psi}$ after the external current is switched off at $t_1$, thereby excluding the transient regime. The solid lines correspond to power-law fits of the form $\Delta y \propto \Delta x^\beta$. The inset shows the time evolution of one of the coordinates.}
    \label{fig:pinning}
\end{figure}

In Fig.~\ref{fig:pinning}, we illustrate the pinning dynamics of elliptical vortices for different values of $\lambda_1$, with $\lambda_2=0$. The inset shows the time evolution of one coordinate of the core position, starting from the pinning center at $t=0$. At sufficiently long times, when the vortex is close to the defect center, its dynamics is well described by Eq. \eqref{eq:pindin}. 
The main panel shows the normalized in-plane relaxation trajectories ($t>t_1$). We observe that even far from the pinning center, where the time dependence no longer follows the exponential decay, the curvature of the trajectories remain characterized by the coefficient $\beta$. In fact, Eq. \eqref{eq:beta} may remain valid beyond the harmonic potential approximation \cite{Tissera_thesis}.

\begin{figure}[htbp]
      \includegraphics[width=1.0\columnwidth]{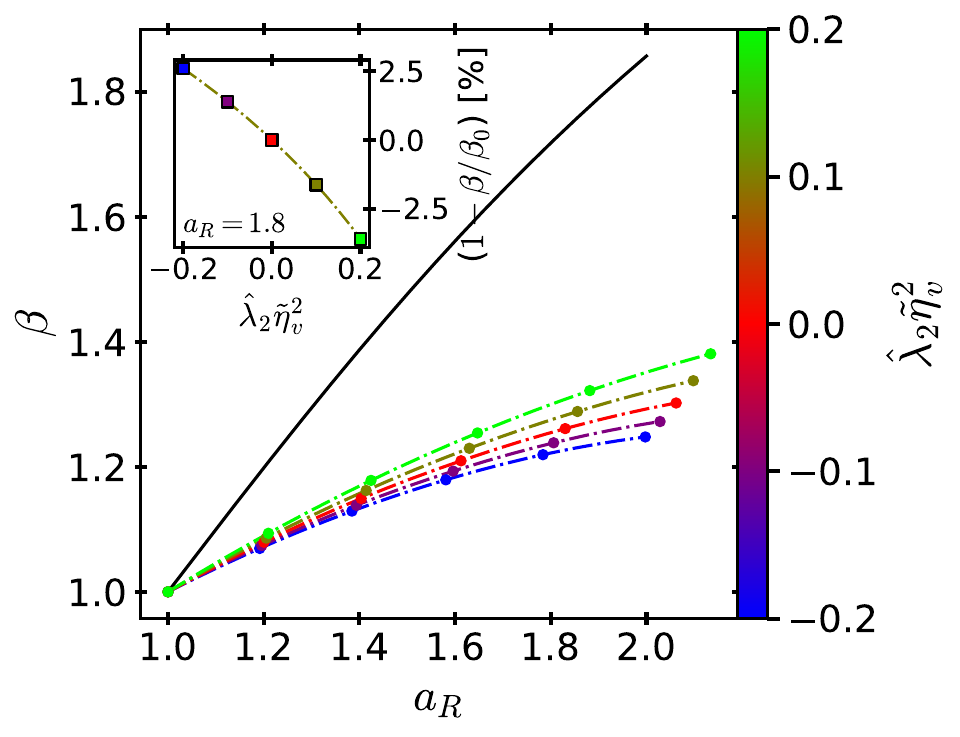}
 \caption{Vortex-trajectory anisotropy coefficient, $\beta$, as a function of the vortex-core aspect ratio $a_R$ for several values of the biquadratic coupling amplitude (color gradient). The solid line represents the prediction of the simplified analytical model given in Eq.~\eqref{eq:betamodel}. The inset quantifies the discrepancy between $\beta(\lambda_2)$ and $\beta_0=\beta(\lambda_2=0)$ for $a_R=1.8$,
as a function of $\lambda_2$.}
 \label{fig:res_beta}
\end{figure}

In Fig.~\ref{fig:res_beta}, we show the behavior of $\beta$ as a function of the vortex-core anisotropy $a_R$ for different values of the biquadratic coupling. We verify that these $\beta$ values are consistent with the ratio between the relaxation frequencies, calculated from the previously estimated Labusch constants and viscosities. As expected from the results in Fig. \ref{fig:res_depinning_rescaled}, the curves corresponding to different values of $\lambda_2$ do not collapse, as a consequence of the contribution to $\beta$ arising from the Labusch coefficients. 

An interesting issue concerns the comparison with the analytical approximation for anisotropic superconductors, onto which the case of a uniform and non-dynamical nematic background can be mapped. Indeed, using Eq.~\eqref{eq:labush_ani}, together with the viscosities derived for an anisotropic superconductor within the Hao and Clem (HC) model \cite{hao1991,Menegotto2025}, we obtain
\begin{equation}\label{eq:betamodel}
\beta \approx \frac{1+3a_R^2}{3+a_R^2}.
\end{equation}
As shown by the solid black line in Fig.~\ref{fig:res_beta}, this simplified analytical approach qualitatively reproduces our results but exhibits significant quantitative discrepancies. This behavior is consistent with our previous findings in Ref.~\cite{Menegotto2025} and in Fig. \ref{fig:res_depinning}, where we showed that the full set of TDGL equations, including a dynamical nematic field, yields anisotropic viscosities that cannot be accurately described by the HC model.

Unlike the analytical prediction, our results show that $\beta$ depends on $\lambda_2$ (see inset in Fig. \ref{fig:res_beta}). Moreover, this dependence cannot be explained solely by the vortex-core deformation that accounts for the behavior of $J_c$ and $\nu$ and is therefore not captured by the effective aspect ratio $a_R$. This discrepancy may be understood as follows. In the flux-flow regime, the vortex is far from the CD, and its shape anisotropy is described by $a_R$. At the depinning threshold, the characteristic separation between the CD and the vortex core is of the order of the coherence length, $\xi>\ell$. The defect of size $\ell$ therefore no longer affects the vortex core, and $a_R$ remains a suitable measure of its structure.

In the small-displacement regime, $\Delta x\sim\ell<\xi$ (see Fig.~\ref{fig:pinforce}), where the Labusch coefficient is defined, the defect may subtly affect the structure of the fields. The CD directly modifies the structure of $\psi$ and also affects $\eta$ through the coupling $\lambda_2$. Our results may therefore indicate a more complex modification of the vortex structure that becomes apparent only very near the core ($\sim\ell$) and affects the Labusch coefficients, but not the depinning currents or viscosities. This effect may also depend on the CD amplitude and size, $V_0$ and $\ell$. We leave the study of the CD's influence on the vortex-core structure for future work. Nevertheless, the important result of our calculations is that different pinning properties can exhibit different anisotropies as a consequence of the complex vortex structure, which is influenced by the magnetic field, nematicity, and the CD.

\section{Conclusions}\label{sec:conclusions}

In this work, we studied the pinning and depinning dynamics of a single elliptical Abrikosov vortex interacting with a columnar defect (CD) in a nematic superconductor. We used a time-dependent Ginzburg--Landau (TDGL) model that couples an $s$-wave superconducting order parameter to an Ising-like nematic field. We considered two protocols: in the first, we drove a pinned vortex toward depinning by applying a current along one of the nematic axes; in the second, we tracked the relaxation of the vortex core from an arbitrary position within the trapping potential back toward the pinning center.

From the simulated depinning dynamics, we reconstructed the vortex--defect interaction force along each orthorhombic axis and extracted the Labusch coefficients $\alpha_{L,i}$, the depinning critical current densities $J_{c,i}$, and the vortex viscosities $\nu_{i}$. The trilinear coupling $\lambda_1$, which controls the vortex-core ellipticity, makes the pinning force stronger and shorter-ranged for displacements along the minor axis, and weaker and longer-ranged along the major axis. The biquadratic coupling $\lambda_2$, in turn, mainly changes the overall strength of the pinning force. Analytical estimates based on a uniform nematic background capture several of these trends but do not reproduce the numerical results quantitatively.

When plotted against the numerically determined vortex-core aspect ratio $a_R$, the normalized depinning current densities and viscosities collapse onto common curves for different values of $\lambda_2$. This collapse shows that the effect of $\lambda_2$ on their anisotropy is largely captured by its influence on the vortex-core shape. The Labusch coefficients, by contrast, retain a weak dependence on $\lambda_2$ at fixed $a_R$. Because these coefficients probe the curvature of the pinning potential at its minimum, this residual dependence may reflect a local modification of the vortex core by the CD that is not captured by the aspect ratio of the isolated vortex.

From the vortex relaxation toward the pinning center, we find that its core follows power-law trajectories $r_i \propto r_j^{\,\beta}$, where $\beta = (\alpha_{L,i}/\alpha_{L,j})(\nu_j/\nu_i)$ reflects the combined anisotropies of the Labusch coefficients and the viscous drag. As shown in Fig.~\ref{fig:res_beta}, the curves for different values of $\lambda_2$ do not collapse when plotted against $a_R$. At fixed $a_R$, $\beta$ retains a dependence on $\lambda_2$, consistent with the residual dependence of the Labusch coefficients. 

Taken together, these results show that a single vortex-core aspect ratio does not account for the anisotropy of every observable. The depinning current density $J_c$, the Labusch coefficient $\alpha_L$, and the vortex viscosity $\nu$ can probe different aspects of the vortex structure. This distinction may be particularly important when the anisotropy is induced by a spatially varying dynamical field, such as the nematic field in the TDGL framework.

These results also bear on the recently proposed altermagnetic superconductors. In those systems, a similar coupling in the free energy functional emerges from the interaction between altermagnetism and superconductivity \cite{altermagnetic_vortex, altermagnetic_GL}. For a superconductor hosting a collinear $d$-wave altermagnetic order, Ref.~\cite{altermagnetic_vortex} considers the free-energy functional
\begin{equation}\label{eq:Falter}
    F = F_S + K\int_V \left[
        \frac{\hbar^2}{2m} B_z 
        \bigl(|\mathcal{D}_x\psi|^2 - |\mathcal{D}_y\psi|^2\bigr)
    \right] dV,
\end{equation}
and studies the static GL equations for an isolated vortex within the London approximation, obtaining an elliptical vortex-core with aspect ratio $a_R = \sqrt{(1+|Kh_0|)/(1-|Kh_0|)}$, where $h_0 \propto \phi_0/(2\pi\lambda_L^2)$ is the magnetic field inside the core. Despite the differences between the two systems, the close formal similarity between Eq.~\eqref{eq:Falter} and Eq.~\eqref{eq: FSN} suggests a qualitative correspondence between their vortex dynamics. In the nematic case, the in-plane anisotropy is governed by the nematic order parameter $\eta$, whereas, in the altermagnetic case the effective-mass anisotropy is controlled by the coupling between the external magnetic field and the Néel vector. In particular, the ellipticity of Abrikosov vortices, controlled by the orientation and strength of the external magnetic field, may have direct consequences for experimentally observable quantities analogous to those induced by nematic order. A more detailed investigation of this scenario could be carried out by extending the GL framework of Ref.~\cite{altermagnetic_vortex} to the time-dependent regime, a direction we leave for future work.

Altogether, our results provide a quantitative characterization of the anisotropic vortex-defect interaction in nematic superconductors and establish a methodological framework based on TDGL simulations to study these properties.

\section*{Acknowledgments}

This work was partially supported by the University of Buenos Aires (UBACyT 20020220100129BA) and CONICET (PIP 112202101004760), Argentina. We specially thank Mariano Marziali Bermúdez and Juan Schmidt for useful discussions. We are also very grateful to Eduardo Fradkin and Pablo Mininni for their invaluable contributions to this research.

The computational resources used in this work were provided (in part) by the HPC center DIRAC, funded by Instituto de Fisica de Buenos Aires (UBA-CONICET) and part of SNCAD-MinCyT initiative, Argentina. 

The authors acknowledge the use of the Clementina XXI supercomputer, located at the Servicio Meteorológico Nacional, for providing part of the computational resources required for this research.

\bibliographystyle{unsrt}
\bibliography{bib}

@article{Benites_2026,
doi = {10.1088/1361-648X/ae4438},
url = {https://doi.org/10.1088/1361-648X/ae4438},
year = {2026},
month = {mar},
publisher = {IOP Publishing},
volume = {38},
number = {9},
pages = {095702},
author = {Benites, Talles and Presotto, Alice and Guiráo Presotto, Adriana and Barba-Ortega, J. and Malvezzi, André Luiz and Sardella, Edson and Duarte, Elwis Carlos Sartorelli and Izquierdo, Rodolfo and Zadorosny, Rafael},
title = {Resistive states due to the interplay of flux flow and vortex dynamics in artificially defected granular superconductors within the {Ginzburg–Landau} theory},
journal = {Journal of Physics: Condensed Matter}
}

@article{Blatter1994,
	author = {G. Blatter and  M. V. Feigel'man and V. B. Geshkenbein and  A. I. Larkin and V. M. Vinokur},
	title = {Vortices in high-temperature superconductors},
	journal = {Rev. Mod. Phys.},
	year = {1994},
	volume = {66},
	pages = {1125},
  doi = {10.1103/RevModPhys.66.1125}
}

@article{Menegotto2025,
  title = {Vortex flow anisotropy in nematic superconductors},
  author = {Castillo Menegotto, F. and Severino, R. S. and Mininni, P. D. and Fradkin, E. and Bekeris, V. and Pasquini, G. and Lozano, G. S.},
  journal = {Phys. Rev. B},
  volume = {112},
  issue = {13},
  pages = {134506},
  numpages = {11},
  year = {2025},
  month = {Oct},
  publisher = {American Physical Society},
  doi = {10.1103/p7ml-94gq},
  url = {https://link.aps.org/doi/10.1103/p7ml-94gq}
}

@article{Civale1991,
  title = {Vortex confinement by columnar defects in {${\mathrm{YBa}}_{2}$${\mathrm{Cu}}_{3}$${\mathrm{O}}_{7}$} crystals: Enhanced pinning at high fields and temperatures},
  author = {Civale, L. and Marwick, A. D. and Worthington, T. K. and Kirk, M. A. and Thompson, J. R. and Krusin-Elbaum, L. and Sun, Y. and Clem, J. R. and Holtzberg, F.},
  journal = {Phys. Rev. Lett.},
  volume = {67},
  issue = {5},
  pages = {648--651},
  numpages = {0},
  year = {1991},
  month = {Jul},
  publisher = {American Physical Society},
  doi = {10.1103/PhysRevLett.67.648},
  url = {https://link.aps.org/doi/10.1103/PhysRevLett.67.648}
}

@incollection{Civale2003,
  author    = {Civale, Leonardo and Silhanek, Alejandro V. and Pasquini, Gabriela},
  title     = {Angular dependent vortex dynamics in superconductors with columnar defects},
  booktitle = {Studies of High Temperature Superconductors},
  editor    = {Narlikar, Anant},
  publisher = {Nova Science Publishers},
  location  = {New York},
  volume    = {49/50},
  pages= {46-91},
  year      = {2003},
  eprint    = {cond-mat/0308505},
  eprinttype = {arXiv},
  address = {New York},
  archivePrefix = {arXiv}
}

@article{daroca2010,
  author = "D. Pérez Daroca and G. S. Lozano and G. Pasquini and V. Bekeris",
  title = "Depinning and dynamics of ac driven vortex lattices in random media",
  journal = "Phys. Rev. B",
  volume = "81",
  pages = "184520",
  year = "2010",
  doi = {10.1103/PhysRevB.81.184520}
}

@article{altermagnetic_GL,
  title = {Interplay between superconductivity and altermagnetism in disordered materials and heterostructures},
  author = {de las Heras, Rodrigo and Kokkeler, Tim and Ili\ifmmode \acute{c}\else \'{c}\fi{}, Stefan and Tokatly, Ilya V. and Bergeret, F. Sebastian},
  journal = {Phys. Rev. B},
  volume = {113},
  issue = {14},
  pages = {144516},
  numpages = {14},
  year = {2026},
  month = {Apr},
  publisher = {American Physical Society},
  doi = {10.1103/b29q-nygd},
  url = {https://link.aps.org/doi/10.1103/b29q-nygd}
}

@article{Embon2015,
title = "Probing dynamics and pinning of single vortices in superconductors at nanometer scales",
author = "L. Embon and Y. Anahory and A. Suhov and D. Halbertal and J. Cuppens and A. Yakovenko and A. Uri and Y. Myasoedov and Rappaport, M. L. and Huber, M. E. and A. Gurevich and E. Zeldov",
year = "2015",
month = jan,
day = "7",
doi = "10.1038/srep07598",
language = "English (US)",
volume = "5",
journal = {Scientific Reports},
issn = "2045-2322",
publisher = "Nature Research",
  pages = {7598}
}

@article{Embon2017,
  author    = {Embon, L. and Anahory, Y. and Jeli{\'c}, {\v{Z}}. L. and Lachman, E. O. and Myasoedov, Y. and Huber, M. E. and Mikitik, G. P. and Silhanek, A. V. and Milo{\v{s}}evi{\'c}, M. V. and Gurevich, A. and Zeldov, E.},
  title     = {Imaging of super-fast dynamics and flow instabilities of superconducting vortices},
  journal   = {Nature Communications},
  volume    = {8},
  number    = {1},
  pages     = {85},
  year      = {2017},
  doi       = {10.1038/s41467-017-00089-3}
}

@article{Gurevich2007,
doi = {10.1088/0953-2048/20/9/S03},
url = {https://doi.org/10.1088/0953-2048/20/9/S03},
year = {2007},
month = {aug},
publisher = {},
volume = {20},
number = {9},
pages = {S128},
author = {Gurevich, A},
title = {Pinning size effects in critical currents of superconducting films},
journal = {Superconductor Science and Technology}
}

@article{Gutierrez2026,
	author={Perdomo-Gutiérrez, M. A. and Prada-Suarez, J. and Rojas-Herrera, X. and Barba-Ortega, J. and Aguirre, C. A.},
	title={{Abrikosov} vortex dynamics in mesoscopic superconductors with polygonal defect geometries},
	journal={Physica Scripta},
	url={https://doi.org/10.1088/1402-4896/ae68a4},
	year={2026},
  volume = {101},
  number = {22},
  pages = {225901},
  doi = {10.1088/1402-4896/ae68a4}
}

@article{hao1991,
author = "Z. Hao and J. R. Clem",
title = {Viscous flux motion in anisotropic type-{II} superconductors in low fields},
journal = {IEEE Trans. Magn.},
volume = "27",
pages = "1086",
year = "1991",
  doi = {10.1109/20.133368}
}

@article{Hohenberg-1977,
    author = {P. C. Hohenberg and B. I. Halperin} ,
    title = {Theory of dynamic critical phenomena},
    journal = {Reviews of Modern Physics},
    year = {1977},
    volume = 49,
    pages = 435,
    doi = {10.1103/RevModPhys.49.435}
}

@article{Li2026irradiation,
  author    = {Li, Yuxiang and Liu, Ningning and Guo, Ziheng and Chen, Liangkang
               and Gong, Dongliang and Wang, Dongliang and Ma, Yanwei},
  title     = {Irradiation-Induced Defect Engineering in {REBCO} Coated Conductors:
               Mechanisms, Effects, and Perspectives},
  journal   = {Materials},
  volume    = {19},
  number    = {2},
  pages     = {300},
  year      = {2026},
  doi       = {10.3390/ma19020300},
  publisher = {MDPI},
}

@article{Maurer1998,
doi = {10.1088/0953-8984/10/33/012},
url = {https://doi.org/10.1088/0953-8984/10/33/012},
year = {1998},
month = {aug},
publisher = {},
volume = {10},
number = {33},
pages = {7429},
author = {S M Maurer and N-C Yeh and T A Tombrello},
title = {Numerical calculation of the vortex-columnar-defect interaction and critical currents in extreme type-{II} superconductors - a two-dimensional model based on the {Ginzburg-Landau} approximation},
journal = {Journal of Physics: Condensed Matter}
}

@misc{altermagnetic_vortex,
      title={{Abrikosov} vortices in altermagnetic superconductors},
      author={A. A. Mazanik and F. S. Bergeret},
      year={2026},
      howpublished={arXiv:2604.15204},
      eprint={2604.15204},
      archivePrefix={arXiv},
      primaryClass={cond-mat.supr-con},
      url={https://arxiv.org/abs/2604.15204},
}

@article{Nelson1,
  title = {Boson localization and pinning by correlated disorder in high-temperature superconductors},
  author = {Nelson, David R. and Vinokur, V. M.},
  journal = {Phys. Rev. Lett.},
  volume = {68},
  issue = {15},
  pages = {2398--2401},
  numpages = {0},
  year = {1992},
  month = {Apr},
  publisher = {American Physical Society},
  doi = {10.1103/PhysRevLett.68.2398},
  url = {https://link.aps.org/doi/10.1103/PhysRevLett.68.2398}
}

@article{Nelson2,
  title = {Boson localization and correlated pinning of superconducting vortex arrays},
  author = {Nelson, David R. and Vinokur, V. M.},
  journal = {Phys. Rev. B},
  volume = {48},
  issue = {17},
  pages = {13060--13097},
  numpages = {0},
  year = {1993},
  month = {Nov},
  publisher = {American Physical Society},
  doi = {10.1103/PhysRevB.48.13060},
  url = {https://link.aps.org/doi/10.1103/PhysRevB.48.13060}
}

@article{putilov2019,
  title = {Vortex-core properties and vortex-lattice transformation in {FeSe}},
  author = {Putilov, A. V. and Di Giorgio, C. and Vadimov, V. L. and Trainer, D. J. and Lechner, E. M. and Curtis, J. L. and Abdel-Hafiez, M. and Volkova, O. S. and Vasiliev, A. N. and Chareev, D. A. and Karapetrov, G. and Koshelev, A. E. and Aladyshkin, A. Yu. and Mel'nikov, A. S. and Iavarone, M.},
  journal = {Phys. Rev. B},
  volume = {99},
  issue = {14},
  pages = {144514},
  numpages = {14},
  year = {2019},
  month = {Apr},
  publisher = {American Physical Society},
  doi = {10.1103/PhysRevB.99.144514},
  url = {https://link.aps.org/doi/10.1103/PhysRevB.99.144514}
}

@article{Ren2026,
  author    = {Ren, Tong and Sun, Yue and Okayasu, Satoru and Sakagami, Ryousuke
               and Shi, Zhi Xiang and Tamegai, Tsuyoshi},
  title     = {Control of twin boundaries and vortex penetration in {FeSe}
               by introduction of columnar defects},
  journal   = {Superconductor Science and Technology},
  volume    = {39},
  number    = {6},
  pages     = {065003},
  year      = {2026},
  doi       = {10.1088/1361-6668/ae6c99},
  publisher = {IOP Publishing},
}

@article{Sadovskyy2016,
  title = {Simulation of the Vortex Dynamics in a Real Pinning Landscape of {${\mathrm{YBa}}_{2}{\mathrm{Cu}}_{3}{\mathrm{O}}_{7\ensuremath{-}\ensuremath{\delta}}$} Coated Conductors},
  author = {Sadovskyy, I. A. and Koshelev, A. E. and Glatz, A. and Ortalan, V. and Rupich, M. W. and Leroux, M.},
  journal = {Phys. Rev. Appl.},
  volume = {5},
  issue = {1},
  pages = {014011},
  numpages = {7},
  year = {2016},
  month = {Jan},
  publisher = {American Physical Society},
  doi = {10.1103/PhysRevApplied.5.014011},
  url = {https://link.aps.org/doi/10.1103/PhysRevApplied.5.014011}
}

@article{schmid,
author = "A. Schmid",
title = "A time dependent {Ginzburg-Landau} equation and its application to the problem of resistivity in the mixed state",
journal = {Phys. Kondens. Mater.},
volume = "5",
pages = "302",
year = "1966",
  doi = {10.1007/bf02422669}
}

@article{Severino2022,
  author = {Severino, R. S. and Mininni, P. D. and Fradkin, E. and Bekeris, V. and Pasquini, G. and Lozano, G. S.},
  title = {Vortices in a {Ginzburg-Landau} theory of superconductors with nematic order},
  journal = "Phys. Rev. B",
  volume = "106",
  pages = "094512",
  year = "2022",
  doi = {10.1103/PhysRevB.106.094512}
}

@article{Severino2024,
  author = {Severino, R. S. and Mininni, P. D. and Fradkin, E. and Bekeris, V. and Pasquini, G. and Lozano, G. S.},
  title = {{Ginzburg-Landau} approach to the vortex–domain wall interaction in superconductors with nematic order},
  journal = "Phys. Rev. B",
  volume = "109",
  pages = {094513},
  year = "2024",
  doi = {10.1103/PhysRevB.109.094513}
}

@article{Silhanek1999,
  title = {Evidence for vortex staircases in the whole angular range due to competing correlated pinning mechanisms},
  author = {Silhanek, A. and Civale, L. and Candia, S. and Nieva, G. and Pasquini, G. and Lanza, H.},
  journal = {Phys. Rev. B},
  volume = {59},
  issue = {21},
  pages = {13620--13623},
  numpages = {0},
  year = {1999},
  month = {Jun},
  publisher = {American Physical Society},
  doi = {10.1103/PhysRevB.59.13620},
  url = {https://link.aps.org/doi/10.1103/PhysRevB.59.13620}
}

@article{Torsello2020,
  author    = {Torsello, D and Gerbaldo, R and Gozzelino, L and Laviano, F
               and Takahashi, A and Park, A and Pyon, S and Ichinose, A
               and Tamegai, T and Ghigo, G},
  title     = {Twofold role of columnar defects in iron based superconductors},
  journal   = {Superconductor Science and Technology},
  volume    = {33},
  number    = {9},
  pages     = {094012},
  year      = {2020},
  doi       = {10.1088/1361-6668/aba350},
  publisher = {IOP Publishing},
}

@article{Winiecki2002,
  title = {Time-dependent {Ginzburg-Landau} simulations of the voltage-current characteristic of type-{II} superconductors with pinning},
  author = {Winiecki, T. and Adams, C. S.},
  journal = {Phys. Rev. B},
  volume = {65},
  issue = {10},
  pages = {104517},
  numpages = {5},
  year = {2002},
  month = {Feb},
  publisher = {American Physical Society},
  doi = {10.1103/PhysRevB.65.104517},
  url = {https://link.aps.org/doi/10.1103/PhysRevB.65.104517}
}

@article{zhang_2019,
  author = {Zhang, Irene P. and Palmstrom, Johanna C. and Noad, Hilary and Bishop-Van Horn, Logan and Iguchi, Yusuke and Cui, Zheng and Mueller, Eli and Kirtley, John R. and Fisher, Ian R. and Moler, Kathryn A.},
  title = "Imaging anisotropic vortex dynamics in \ch{FeSe}",
  journal = {Phys. Rev. B},
  volume = "100",
  pages = "024514",
  year = "2019",
  doi = {10.1103/PhysRevB.100.024514}
}

@article{zhang_2015,
  title = {Single-vortex pinning and penetration depth in superconducting {${\mathrm{NdFeAsO}}_{1\ensuremath{-}x}{\mathrm{F}}_{x}$}},
  author = {Zhang, Jessie T. and Kim, Jeehoon and Huefner, Magdalena and Ye, Cun and Kim, Stella and Canfield, Paul C. and Prozorov, Ruslan and Auslaender, Ophir M. and Hoffman, Jennifer E.},
  journal = {Phys. Rev. B},
  volume = {92},
  issue = {13},
  pages = {134509},
  numpages = {13},
  year = {2015},
  month = {Oct},
  publisher = {American Physical Society},
  doi = {10.1103/PhysRevB.92.134509},
  url = {https://link.aps.org/doi/10.1103/PhysRevB.92.134509}
}

@article{ghosta,
author = "P. D. Mininni and D. Rosenberg and R. Reddy and A. Pouquet",
title = {A hybrid {MPI–OpenMP} scheme for scalable parallel pseudospectral computations for fluid turbulence},
journal = "Parallel Computing",
volume = "37",
pages = "316",
year = "2011",
  doi = {10.1016/j.parco.2011.05.004}
}

@article{ghostb, 
	author = "D. Rosenberg and P. D. Mininni and R. Reddy and A. Pouquet",
	title = {{GPU} parallelization of a hybrid pseudospectral geophysical turbulence framework using {CUDA}},
	journal = "Atmosphere",
	volume = "11",
	pages = "178",
	year = "2020",
  doi = {10.3390/atmos11020178}
}

@misc{Tissera_thesis,
  author       = {Lucas Tissera},
  title        = {Efectos de la nematicidad en la dinámica de vórtices superconductores en presencia de defectos columnares},
  howpublished = {Tesis de licenciatura, FCEyN, Universidad de Buenos Aires},
  year         = {2026}
}

@article{vega1976,
  title = {Classical vortex solution of the {Abelian Higgs} model},
  author = {de Vega, H. J. and Schaposnik, F. A.},
  journal = {Phys. Rev. D},
  volume = {14},
  issue = {4},
  pages = {1100--1106},
  numpages = {0},
  year = {1976},
  month = {Aug},
  publisher = {American Physical Society},
  doi = {10.1103/PhysRevD.14.1100},
  url = {https://link.aps.org/doi/10.1103/PhysRevD.14.1100}
}

@article{Fente2016,
  title = {Field dependence of the vortex core size probed by scanning tunneling microscopy},
  author = {Fente, A. and Herrera, E. and Guillam{\'o}n, I. and Suderow, H. and Ma{\~n}as-Valero, S. and Galbiati, M. and Coronado, E. and Kogan, V. G.},
  journal = {Phys. Rev. B},
  volume = {94},
  issue = {1},
  pages = {014517},
  numpages = {9},
  year = {2016},
  month = {Jul},
  publisher = {American Physical Society},
  doi = {10.1103/PhysRevB.94.014517},
  url = {https://link.aps.org/doi/10.1103/PhysRevB.94.014517}
}

@article{chow2011,
  title = {Nematic order in the vicinity of a vortex in superconducting {FeSe}},
  author = {Chowdhury, Debanjan and Berg, Erez and Sachdev, Subir},
  journal = {Phys. Rev. B},
  volume = {84},
  issue = {20},
  pages = {205113},
  numpages = {9},
  year = {2011},
  month = {Nov},
  publisher = {American Physical Society},
  doi = {10.1103/PhysRevB.84.205113},
  url = {https://link.aps.org/doi/10.1103/PhysRevB.84.205113}
}

@article{Bespalov_2013,
doi = {10.1088/0953-2048/26/8/085014},
url = {https://doi.org/10.1088/0953-2048/26/8/085014},
year = {2013},
month = {jul},
publisher = {IOP Publishing},
volume = {26},
number = {8},
pages = {085014},
author = {Bespalov, A A and Mel’nikov, A S},
title = {Abrikosov vortex pinning on a cylindrical cavity inside the vortex core: formation of a bound state and depinning},
journal = {Superconductor Science and Technology}
}

\clearpage

\setcounter{page}{1}
\setcounter{section}{0}
\setcounter{figure}{0}
\setcounter{table}{0}
\setcounter{equation}{0}

\renewcommand{\thepage}{S\arabic{page}}
\renewcommand{\thesection}{S\arabic{section}}
\renewcommand{\thefigure}{S\arabic{figure}}
\renewcommand{\thetable}{S\arabic{table}}
\renewcommand{\theequation}{S\arabic{equation}}

\clearpage
\onecolumngrid

\begin{center}
    \textbf{\large Supplementary Material: Anisotropic vortex pinning and depinning dynamics in nematic superconductors with columnar defects} \\[0.5cm]
    \normalsize F. Castillo Menegotto, V. I. Bekeris, G. Pasquini and  G. S. Lozano\\
    \textit{Universidad de Buenos Aires, Facultad de Ciencias Exactas y Naturales, Departamento de Física. Ciudad Universitaria, 1428, Buenos Aires, Argentina.}\\
    \textit{CONICET - Universidad de Buenos Aires, Instituto de Física de Buenos Aires (IFIBA). Buenos Aires, Argentina}
\end{center}
\vspace{0.5cm}

\section{Influence of the magnetic field in the vortex core structure}

For an isolated vortex with cylindrical symmetry in an infinite, homogeneous superconductor, the static GL equations are well known. Introducing the dimensionless radial coordinate $\rho=r/\xi$, the normalized amplitude $f(r)=|\psi(r)|/|\psi_\infty|$, and the dimensionless vector potential $q(r)=2\pi rA_\theta(r)/\Phi_0$, the GL equations read
\begin{equation}\begin{aligned}
    f''+\frac{f'}{\rho}-\frac{(1-q)^2}{\rho^2}f+f-f^3&=0,\\
    q''-\frac{q'}{\rho}-\frac{f^2}{\kappa^2}(q-1)&=0.
\end{aligned}\end{equation}
Regularity at the vortex center requires $f(\rho)\sim a\rho$ and $q(\rho)\sim b\rho^2$ as $\rho\to0$, while the far-field conditions are $f(\infty)=q(\infty)=1$.

\begin{figure}[ht]
      \includegraphics[width=0.9\columnwidth]{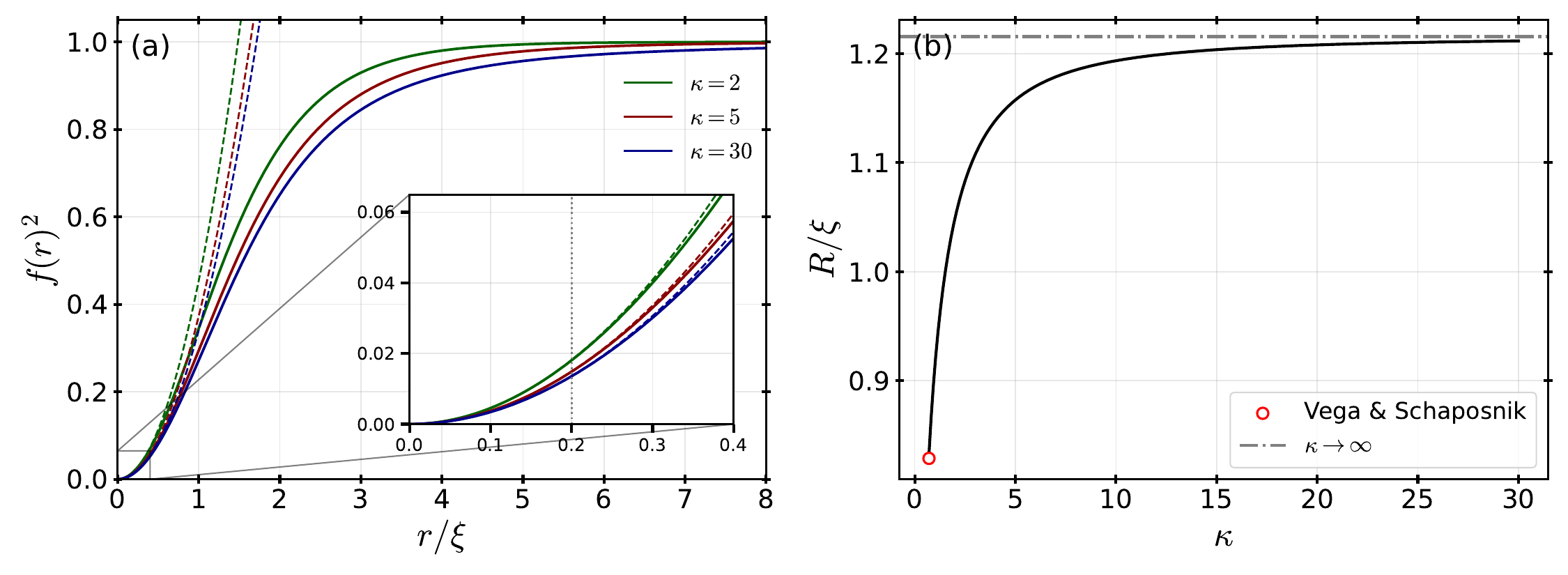}
 \caption{(a) Numerical vortex profiles $f(r)$, for $\kappa = 2$, $5$ and $30$ (solid lines). Dashed lines show the small-$r$ approximation $f^2(r) = r^2/(2 R^2)$. The inset shows a zoom of the core region and the dotted vertical line marks the cutoff $r = 0.2\,\xi$ used in the fit that determines $R$. (b) Normalized core size $R/\xi$ as a function of $\kappa$. The dash-dotted line indicates the limiting value for $\kappa \to \infty$, and the red dot indicates the analytical solution by Vega and Schaposnik \cite{vega1976}.}
 \label{fig:xieffkappa}
\end{figure}

We solved these equations numerically for different values of $\kappa$. The resulting vortex profiles $f(\rho)$ are shown in Fig.~\ref{fig:xieffkappa}(a). For each solution, the near-core effective length is given by $R=\xi/(\sqrt{2}a)$ and, as shown in Fig.~\ref{fig:xieffkappa}(b), depends on $\kappa$. In the limit $\kappa\to\infty$, magnetic screening becomes negligible on the scale of $\xi$, so that $q\approx 0$. In this limit, we obtain numerically $R/\xi\approx 1.216$ (gray dashed line). On the other hand, in a seminal work, de Vega and Schaposnik \cite{vega1976} found an exact solution in the critical case $\kappa_c=1/\sqrt{2}$, yielding $R/\xi\simeq0.82879\ldots$ (red dashed lines), consistent with our calculations.

The relationship between the vortex-core size and the coherence length can be studied experimentally using scanning tunneling microscopy (STM). For instance, in Ref.~\cite{Fente2016}, the authors analyze the order parameter structure to study the magnetic field dependence of the vortex-core size and find that it differs from $\xi$ by a material-dependent numerical factor. Nevertheless, those particular results describe a vortex lattice rather than an isolated vortex.

\section{Vortex-core anisotropy in the general nematic case}

\begin{figure}[ht]
    \includegraphics[width=1.0\columnwidth]{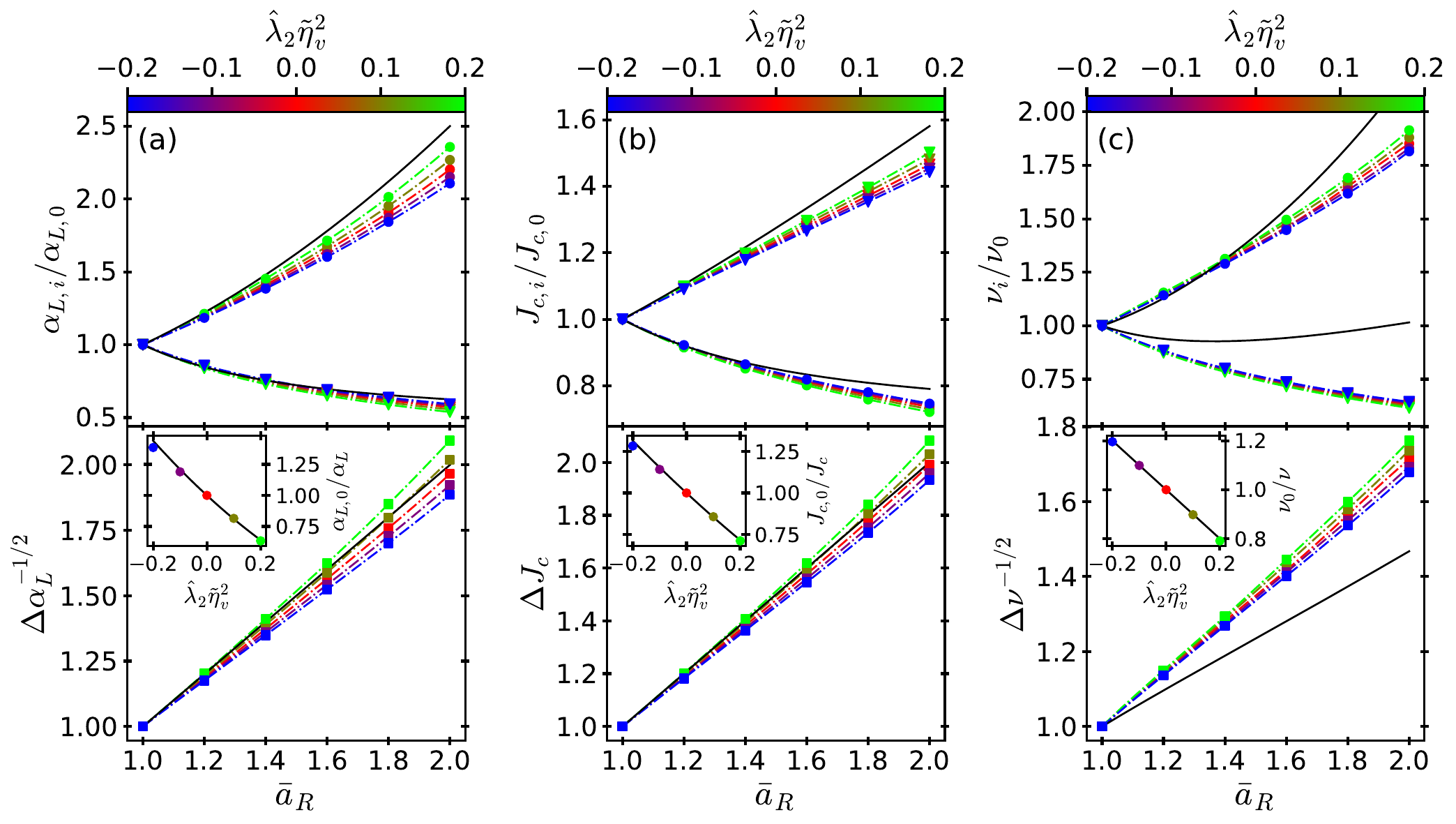}
    \caption{(a) Labusch coefficients, (b) depinning critical current densities, and (c) viscosities as functions of the analytically estimated vortex-core aspect ratio $\bar a_{R}$, for various values of $\lambda_2$ (color scale). The upper panels show the values corresponding to the two principal axes of the elliptical vortex core (\textbullet: major axis $>$; {\scriptsize$\blacktriangledown$}: minor axis $<$). All results are normalized by their values in the isotropic nematic case. The lower panels display the anisotropy of each quantity. The solid black lines correspond to the simple analytical approach described in Sec.~\ref{sec:cdefects}.}
    \label{fig:res_depinning}
\end{figure}

\begin{figure}[ht]
    \includegraphics[width=0.45\columnwidth]{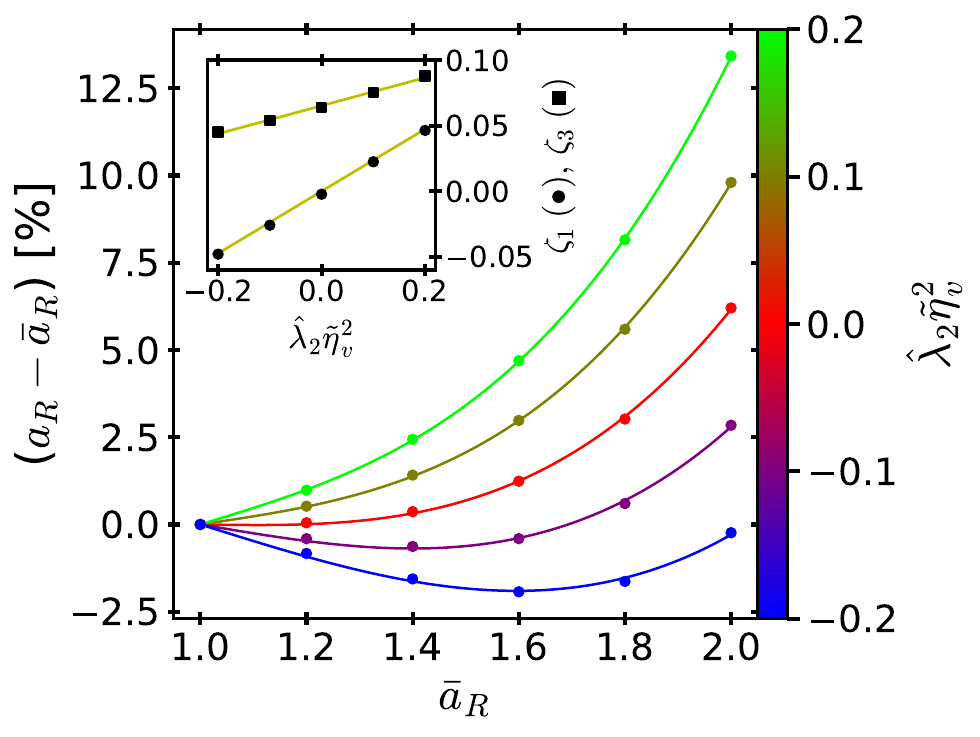}
    \caption{Correspondence between the aspect ratio parameter obtained from the analytical model $\bar a_R$ and the measured numerical aspect ratio $a_R$. We fit $a_R(\bar a_R)$ with a cubic function with parameters $\zeta_1$ and $\zeta_3$ (solid lines; see text). In the inset we display the parameters dependency in $\lambda_2$ and their linear fit (solid lines).}
    \label{fig:aspectratio}
\end{figure}

In Fig.~\ref{fig:res_depinning}, we show the relevant pinning and vortex dynamical properties, $\alpha_L$, $J_c$, and $\nu$, as functions of the uniform nematic background aspect ratio, which is related to the parameters $\lambda_1$ and $\lambda_2$ through Eq.~\eqref{eq: aspect ratio}. In this section, we denote this parameter by $\bar a_R$ to distinguish it from the numerically estimated $a_R$. As shown in Fig.~\ref{fig:res_depinning_rescaled}, the apparent dependence on $\lambda_2$ can be largely accounted for by numerically evaluating the \textit{actual} vortex-core shape, causing the curves to approximately collapse. In fact, within the GL framework, the vortex core in the presence of nematicity exhibits a non-trivial structure that depends on the coupling parameters (see Ref.~\cite{Severino2022}). By evaluating the numerical superconducting order parameter field $\psi$ near the vortex core, we directly measure 
the vortex ratio $a_R$ and analyze its dependence on the coupling parameters, as shown in Fig.~\ref{fig:aspectratio}. We find that this dependence is well described by
\begin{equation}
    a_R \approx \bar a_R + \zeta_1 (\bar a_R-1) + \zeta_3 (\bar a_R-1)^3,
\end{equation}
where $\zeta_1$ and $\zeta_3$ are fitting parameters that, to first approximation, depend linearly on the biquadratic coupling (see the inset of Fig.~\ref{fig:aspectratio}). We emphasize that $\zeta_3(\lambda_2=0)\neq0$. This behavior can be attributed to the fact that, even in the absence of biquadratic coupling, the trilinear term induces a non-negligible spatial structure in $\eta$. The precise values of these constants depend on the specific parameters of the problem, such as the ratio between $\xi$ and $l_\eta$, since the detailed vortex-core structure is determined by the full solution of the coupled equations.

\section{Vortex Viscosity}

In a previous paper \cite{Menegotto2025}, we derived analytical expressions for the viscosities in a superconductor with a uniform nematic background by mapping them from the Hao--Clem model for intrinsically anisotropic superconductors. If we assume an isotropic normal-state conductivity, $\sigma_a = \sigma_b$ (which does not correspond to the experimental case but does not affect the numerically derived pinning properties) and express the result as a function of the aspect ratio using Eq.~\eqref{eq: aspect ratio}, we obtain the corresponding approximation for the viscosities along both directions (shown as solid black lines in panel c of Figs.~\ref{fig:res_depinning_rescaled} and \ref{fig:res_depinning})
\begin{equation}\begin{aligned}
    \nu_> & \approx \left(\frac{1+4 a_R^2+3a_R^4}{8a_R}^3\right)\nu_0,\\
    \nu_< & \approx \left(\frac{3+4 a_R^2+a_R^4}{8a_R}\right)\nu_0,\\
    \Delta \nu & =  \frac{\nu_>}{\nu_<} \approx \frac{1}{a_R^2}\frac{1+3a_R^2}{3+a_R^2}.
\end{aligned}\end{equation}
where $\nu_0 = \nu_{BS}(1-\bichat\tilnem_v^2)$ is the viscosity in the isotropic but nematic case ($a_R=1$).

\end{document}